\documentclass{article}

\usepackage[a4paper,top=2cm,bottom=2cm,left=3cm,right=3cm,marginparwidth=1.75cm]{geometry}

\usepackage{algorithm}
\usepackage{algpseudocode}

\usepackage[normalem]{ulem}

\usepackage{graphicx} 
\usepackage{subcaption}
\usepackage{comment}
\usepackage{adjustbox}
\usepackage{amsmath}
\usepackage{amssymb}
\usepackage{tikz-cd} 
\usetikzlibrary{fadings}
\usepackage{fancyvrb} 
\usepackage{amsthm}
\usepackage{array}

\usepackage{cite}
\usepackage[colorlinks=true, allcolors=blue]{hyperref}

\usepackage{color}

\renewcommand{\P}{\mathbb{P}}

\newcommand{\R}{\mathbb{R}}
\newcommand{\Z}{\mathbb{Z}}
\newcommand{\N}{\mathbf{N}}
\newcommand{\M}{\mathbf{M}}

\usepackage{amsthm}
\theoremstyle{plain}
\newtheorem{theorem}{Theorem}[section]
\newtheorem{proposition}[theorem]{Proposition}
\newtheorem{lemma}[theorem]{Lemma}
\newtheorem{corollary}[theorem]{Corollary}
\theoremstyle{definition}
\newtheorem{definition}[theorem]{Definition}

\newtheorem{conjecture}[theorem]{Conjecture}

\title{Classification of projecting tops with applications~for~$G_2$~manifolds}
\author{Andreas P. Braun$^{a}$, Elli Heyes$^{b}$, Magdalena Larfors$^{c}$}
\date{}

\begin{document}

\maketitle

\begin{center}

\vspace{0.15 cm}
{\fontsize{11}{30}
\textsl{$^{a}$}Department of Mathematical Sciences, Durham University,
Upper Mountjoy Campus, Stockton Rd, Durham DH1 3LE, UK\\[.1cm]
\textsl{$^{b}$} Division of Physics, Mathematics \& Astronomy, California Institute of Technology, Pasadena, CA 91125, USA \\[.1cm]
\textsl{$^{c}$}Department of Physics and Astronomy \& Department of Mathematics, Uppsala~University, Lägerhyddsv. 1, SE-751 20 Uppsala, Sweden\\
}
\vspace{0.25cm}

\end{center}

\begin{abstract}
    We present a large dataset of compact seven-dimensional manifolds with $G_2$ holonomy using the twisted connected sum (TCS) construction. We engineer the K3-fibered building blocks for this construction using projecting tops and compute the Hodge numbers and polarizing lattices of the building blocks directly from the top data. We identify a subclass of projecting tops whose building block families satisfy the deformation-theoretic conditions needed for the orthogonal gluing of Corti, Haskins, Nordstr\"om and Pacini. We classify all tops in this subclass, which gives close to $120,000$ building block families. A large-scale, non-exhaustive search for perpendicular matchings between these building blocks yields over 500 million matching pairs. That is an order of magnitude more than previous constructions, and it covers a more topologically diverse region of the TCS landscape. Following Crowley and Nordstr\"om, we also formulate necessary lattice-theoretic conditions for skew (non-orthogonal) matching. This paves the way for systematically constructing TCS $G_2$ manifolds beyond orthogonal gluing. 
\end{abstract}

\section{Introduction}
\label{sec:intro}

\noindent
String compactifications have provided a wealth of results in both theoretical physics and mathematics. They are the basis for string phenomenology, allowing us to construct phenomenologically interesting models of four-dimensional physics from string theory. They also provide the primary arena in which the UV consistency of low-energy effective field theories can be tested, thereby informing the Swampland program. Moreover, these constructions reveal dualities between different formulations of string theory, and provide means of exploring the non-perturbative completions of string theory, i.e., M-theory and F-theory. Motivated by these applications, in this paper we undertake a systematic construction and study of a large dataset of compact seven-dimensional manifolds with $G_2$ holonomy. 

Historically, most advances in string compactifications are related to Calabi-Yau (CY) manifolds: complex K\"ahler $n$-folds admitting Ricci-flat metrics with holonomy contained in $SU(n)$. 
CY manifolds can be constructed in large numbers using the tools of algebraic and toric geometry. The Kreuzer-Skarke (KS) classification of four-dimensional reflexive polytopes \cite{Kreuzer:2000xy} provides, via Batyrev's construction \cite{batyrev1993dual}, the largest CY collection. 
Other ensembles include CICYs, complete intersection CY configurations in products of projective spaces \cite{Candelas:1987kf}, and subsequent generalizations \cite{Anderson:2015iia}. Together, these datasets have enabled systematic studies of the statistical and phenomenological properties of string compactifications. 
For example, minimally supersymmetric four-dimensional supergravity theories  matching the gauge group and chiral matter families of the  Standard Model have been constructed from string compactifications on CY manifolds, see \cite{Marchesano:2024gul} for a recent pedagogical introduction. Moduli stabilization and string cosmology have been thoroughly explored in CY compactifications, as surveyed, e.g. \cite{Cicoli:2023opf}. 
Within the Swampland program (reviewed in \cite{vanBeest:2021lhn}), the CY manifolds provide an important testing ground. CY geometry has also played a major role in classification programs for quantum field theory (as covered in e.g. \cite{Heckman:2018jxk}). 

Aside from their role in string phenomenology, the CY datasets have played an important role in understanding the geometry of CY manifolds. The symmetry observed in the distributions of the independent Hodge numbers of CY threefolds under the exchange $(h^{1,1},h^{1,2})\leftrightarrow (h^{1,2},h^{1,1})$ provided  compelling evidence for mirror symmetry \cite{Candelas:1989hd}. Moreover, systematic studies \cite{Green:1988bp} of complete intersection CY threefolds have helped establish connections between apparently distinct families through conifold transitions, providing evidence for a connected web of CY geometries. 
More generally, datasets of mathematical objects are valuable resources for  mathematics. The exploration of examples is an important part of mathematical research, often providing the intuition needed to formulate conjectures, identify counterexamples and develop proofs. Having access to a large collection of examples therefore directly facilitates mathematical discovery. With the growing use of artificial intelligence and machine learning in mathematics, which can help uncover patterns and structures in large amounts of data, the availability of high-quality mathematical datasets is becoming increasingly important.

In some sense $G_2$ manifolds can be viewed as the seven-dimensional analogues of CY $n$-folds, and may be used to construct compactifications of string theory and its non-perturbative completions. For example, $G_2$ compactifications of M-theory result in minimally supersymmetric four-dimensional supergravity theories \cite{Papadopoulos:1995da}, much like compactifications of the heterotic string on CY threefolds. Non-compact, singular $G_2$ manifolds result in local M-theory models that engineer non-abelian gauge theories and chiral matter \cite{Acharya:2001gy,Witten:2001uq,Acharya:2004qe}. For compact $G_2$ spaces, the emergence of non-Abelian gauge groups from appropriate singularities was discussed in 
\cite{Pantev:2009de,Halverson:2014tya,Braun:2017uku,daCGuio:2017ifs,Braun:2018vhk,Barbosa:2019hts,Barbosa:2019bgh}. Moreover, M-theory compactifications on $G_2$ manifolds are related, via string dualities, to CY compactifications of heterotic string theory, type IIA strings, and F-theory, allowing insights from these better-understood settings to inform the study of $G_2$ compactifications and their phenomenology \cite{Acharya:1996ci,Kachru:2001je,Aganagic:2001jm,Braun:2017uku,Braun:2018fdp,Braun:2019wnj,Acharya:2021rvh}. Approaches informed by physics have also recently been used in the study of non-compact $G_2$ geometries in \cite{Acharya:2020vmg,Acharya:2023bth,Braun:2023fqa,Braun:2026wao}. Finally, $G_2$ manifolds also exhibit an analogue of mirror symmetry \cite{Shatashvili:1994zw}, which has been explored in \cite{Acharya:1997rh,Aganagic:2001ug,Blumenhagen:2001jb,Roiban:2001cp,Roiban:2002iv,Gaberdiel:2004vx,Braun:2017ryx,Braun:2017csz,Braun:2023zcm}.  

Clearly, there are incentives from both mathematics and physics to explore the landscape of compact $G_2$ manifolds. To accomplish this, it is necessary to first generate large datasets of such manifolds, analogous to those that exist for CY manifolds. However, constructing such manifolds is considerably harder. In the CY setting, Yau's proof guarantees the existence of a torsion-free $SU(n)$-structure in every K\"ahler class on any compact K\"ahler manifold with trivial canonical bundle. The complex and K\"ahler structures allow one to exploit tools from algebraic geometry and construct large families of such manifolds. 
Unfortunately, in the $G_2$ setting there is no analogue of Yau's theorem, and the existence of a torsion-free $G_2$ structure on a real compact seven-manifold is harder to establish. It requires solving, or proving the solvability of, a non-linear system of partial differential equations.  

It is therefore not surprising that the construction methods for compact $G_2$ manifolds are more involved. The first examples were constructed by Joyce through the resolution of orbifolds obtained as quotients of the seven-torus $T^7$ by finite groups \cite{joyce1,joyce2,joyce_book}. Joyce and Karigiannis subsequently developed further constructions based on resolving orbifolds of CY threefolds times $S^1$ \cite{Joyce_2021}. The other main construction is the twisted connected sum (TCS) construction originally proposed by Donaldson. This method was pioneered by Kovalev \cite{2000math.....12189K}, and substantially developed by Corti, Haskins, Nordstr\"om and Pacini (CHNP) \cite{CHNP12,Corti:2012kd}. A common theme in all of these constructions is the use of simpler geometric spaces, such as flat tori or CY manifolds, whose structures are better understood and can be exploited to construct manifolds with $G_2$ holonomy.

It is the TCS construction that we will focus on in this paper. The idea is to build a compact seven-dimensional $G_{2}$ manifold $M$ starting from two non-compact asymptotically cylindrical (ACyl) CY threefolds $V_\pm$, taking their products $M_\pm = V_\pm \times S^1$, and gluing $M_\pm$ along their asymptotic ends. In the asymptotic regions the ACyl CY threefolds take the form
\[
    V_{\infty,\pm} = \mathbb{R}^+ \times S^1 \times S_\pm,
\]
where $S_\pm$ are K3 surfaces. The gluing diffeomorphism swaps the two circle factors and uses a hyper-K\"ahler rotation to relate the hyper-K\"ahler structures on the two K3s. The construction therefore consists of two main steps: first, constructing the ACyl CY threefolds, and second, establishing the existence of a compatible hyper-K\"ahler rotation between the two asymptotic K3 surfaces. The latter is known as the matching problem and is generally the more challenging of the two. When a matching exists the gluing theorem guarantees that for a sufficiently long neck the resulting compact seven-manifold $M$ admits a torsion-free $G_2$ structure. 

Kovalev first achieved the construction using ACyl CYs obtained from Fano threefolds \cite{2000math.....12189K}, of which there are 105 deformation classes. Later CHNP \cite{CHNP12, Corti:2012kd}, developed a framework for constructing ACyl CY threefolds from the much larger class of semi-Fano threefolds. Their approach introduces building blocks, which are smooth algebraic threefolds $Z$ equipped with a K3 fibration over $\mathbb{P}^1$ satisfying additional conditions. Removing a smooth anticanonical K3 fibre $S$ produces a non-compact threefold $V=Z\backslash S$ admitting an ACyl CY metric. By considering suitable blow-ups of semi-Fano threefolds along smooth curves CHNP were able to construct many examples of building blocks. 

Using the building block framework the matching problem can be reformulated in terms of lattice theory. Associated with each of the building blocks is the polarizing lattice 
\[
N_\pm=\operatorname{im}\left(H^2(Z_\pm,\mathbb{Z})\longrightarrow H^2(S_\pm,\mathbb{Z})\right),
\]
which embeds primitively into the K3 lattice $\Lambda=(-E_8)^{\oplus2}\oplus U^{\oplus3}$. By exploiting the favourable deformation theoretic properties of semi-Fano threefolds, CHNP established sufficient criteria for the existence of compatible hyper-K\"ahler rotations in terms of lattice embeddings $N_\pm\hookrightarrow\Lambda$. In particular, they introduced a strategy called orthogonal gluing in which the polarizing lattices are embedded in $\Lambda$ in such a way that makes the matching conditions between pairs of building blocks in their dataset easy to verify. Using this approach they were able to construct 50 million TCS $G_2$ manifolds from matching pairs of building blocks\footnote{This dataset is not publicly available.}. 

The success of this approach provides a strong foundation for further exploration, with several natural avenues for generalization.
Firstly, the building block framework provides only one way of constructing ACyl CY threefolds, and other more general ACyl CY geometries could in principle be used. Even within the building block framework, there are other possible constructions beyond those considered by CHNP. Secondly, while greatly simplifying the matching problem, orthogonal gluing provides sufficient rather than necessary criteria for the existence of a matching. More general, non-orthogonal configurations of the polarizing lattices $N_\pm$ can also give rise to valid matchings between pairs of building blocks. CHNP demonstrated the possibility of such matchings through a number of ``hand-crafted'' examples. In a more recent paper \cite{2014arXiv1411.0656C}, Crowley and Nordstr\"om (CN) gave sufficient criteria for non-orthogonal (or skew) matching and provided a few more hand-crafted examples. While these examples demonstrate that skew matchings can be realized, their identification has thus far relied on case-by-case analysis rather than systematic searches. 

In this paper, we extend the range of compact TCS $G_2$ manifolds constructed in the literature by considering a broader and more topologically diverse collection of building blocks than those used in \cite{Corti:2012kd} and \cite{2014arXiv1411.0656C}. This in turn gives us an opportunity to explore a more diverse region of the TCS landscape. We employ the construction of building blocks from projecting tops, introduced by one of the authors \cite{Braun:2016igl,Braun:2017uku,Braun:2017ryx}. These are lattice polytopes that define toric varieties in which families of building blocks can be realized as hypersurfaces. This toric approach is combinatorial so is well suited to large-scale investigations; topological properties of the building blocks and the associated polarizing lattices can be computed directly from the polytope data. 

We identify a subclass of projecting tops for which the necessary deformation-theoretic conditions of the building block families are satisfied and orthogonal matching of CHNP can be applied. We classify all projecting tops within this subclass and compute the topological invariants and polarizing lattices of the associated building blocks. Using this set of building blocks, we then carry out a large-scale search for perpendicular matching pairs\footnote{Perpendicular matching is a subclass of orthogonal matching, see Section \ref{sec:matching} for details.}. We find over 500 million matching pairs, and for each we compute the Betti numbers of the resulting compact seven-dimensional $G_2$ manifold and investigate the distribution of these invariants. All code and data is available on \href{https://github.com/elliheyes/TCS_tops}{GitHub} and \href{https://huggingface.co/TCSG2tops}{HuggingFace} respectively. 

Following \cite{2014arXiv1411.0656C}, we also formulate necessary lattice conditions for skew-matching between building blocks constructed from projecting tops, and look for examples of pairs within our dataset satisfying these conditions. These provide candidates for skew-matching pairs. However, unlike in the orthogonal case we do not establish the additional deformation-theoretic results required to guarantee that the compatible lattice configurations can be realized by members of the corresponding building block families. Nevertheless, these results provide a foundation for future work towards the systematic construction of TCS manifolds from skew-matching.

The remainder of this paper is organized as follows. In Section \ref{sec:TCS}, we review the TCS construction, introducing building blocks and the matching problem. In Section \ref{sec:proj-top}, we describe the construction of families of building blocks as hypersurfaces in toric varieties associated with projecting tops. We explain how their Hodge numbers and the intersection form of the polarizing lattice can be computed from combinatorial data of the top polytope, illustrating the procedure through explicit examples. We outline an algorithm for enumerating all projecting tops and present the resulting database of building blocks threefolds. In Section \ref{sec:matching}, we turn to the matching problem. Section \ref{sec:orthogonal_matching} reviews the orthogonal gluing construction of CHNP, including the deformation-theoretic arguments underlying their use of semi-Fano threefolds. In Section \ref{sec:tops_orthogonal_matching}, we identify the subclass of building blocks constructed from projecting tops for which the required deformation theoretic conditions hold, allowing the orthogonal matching criteria to be applied. Section \ref{sec:skew_matching} considers the more general problem of skew matching. We formulate necessary lattice theoretic conditions, review the skew matching theorem of CN and discuss the additional deformation theoretic properties required to establish the existence of geometric matchings for our building block families. In Section \ref{sec:data}, we present the results of our large-scale search for perpendicular matching pairs and analyse the distribution of Betti numbers of the resulting compact $G_2$ manifolds. Some definitions and further technical details are collected in the appendices. Finally, Section \ref{sec:conclusions} summarises our findings and discusses directions for future work. 
\section{TCS G2 manifolds}
\label{sec:TCS}

In this section, we review the construction of TCS $G_2$ manifolds, recalling the relevant definitions and theorems. This serves the dual purpose of also setting our notation. Readers already familiar with this material may proceed directly to the following section. For the relevant background on $G_2$ and K3 manifolds, we refer the reader to \cite{joyce_book}.

\subsection{ACyl CY threefolds}

\begin{definition}\label{def:acyl}
    An \textit{asymptotically cylindrical (ACyl) Calabi-Yau (CY) threefold} is a non-compact CY threefold $X$ such that outside a compact region $K$, $X \setminus K$ as a topological space is isomorphic to $\mathbb{R}^+ \times S^1 \times S$ for a K3 surface $S$. Furthermore, the holomorphic three-form and K\"ahler form on $X$ asymptotically approach \begin{equation}\label{eq:su3acyl}
        \begin{aligned}
            \Omega_\infty &:= (d \theta -i dt) \wedge \Omega_S\\
            J_\infty      &:= dt \wedge d\theta + J_S
        \end{aligned}
    \end{equation} 
    as $t \rightarrow \infty$. Here $t$ and $\theta$ are the coordinates on $\R^+$ and $S^1$, and $J_S, \Omega_S$ are the K\"ahler form and holomorphic two-form on $S$ respectively. 
\end{definition}

Any compact CY manifold admits, within a given Kähler class, a unique Ricci-flat metric. The proof is due to Yau \cite{yau-theorem}. For non-compact CY manifolds existence and uniqueness is not guaranteed in general. However, in \cite{2012arXiv1212.6929H} the authors establish existence and uniqueness of Ricci-flat metrics with the correct asymptotical behaviour for a certain class of ACyl CY manifolds. 

\begin{theorem}
[Lemma 2.40 in \cite{Corti:2012kd}]
    Let $X$ be an ACyl CY threefold with Kähler form $\omega$ and holomorphic top form $\Omega$. The Riemannian product of $S^{1}$ and $X$ gives a real 7-dimensional, asymptotically cylindrical, manifold $M$ with holonomy $SU(3)$ admitting a closed $G_{2}$ structure
    \begin{equation} \label{eq:g2prod}
    \varphi = \omega \wedge d\theta' + \text{Im}\Omega,
\end{equation}
where $\theta'$ is the coordinate on $S^{1}$.
\end{theorem}

Note that the holonomy group is $SU(3) \subset G_2$, reflecting the fact that the first fundamental group of $M$ is $\mathbb{Z}$, due to the $S^1$ factor.

\subsection{Matching} 

Let $X_\pm$ be a pair of non-compact ACyl CY threefolds and let $M_\pm = S^{1} \times X_\pm$ be the corresponding product manifolds. The TCS construction produces a compact $G_2$ manifold $M$ by gluing $M_+$ and $M_-$ along their asymptotic ends, provided that their asymptotic K3 cross-sections $S_\pm$ admit a suitable a hyper-K\"ahler rotation.

\begin{definition}\label{def:matching} Let $S_{\pm}$ be two K3 surfaces equipped with hyper-K\"ahler metrics $g_\pm$ and corresponding triples of complex structures $(I_\pm,J_\pm,K_\pm)$. A \textit{hyper-K\"ahler rotation} $\mathfrak{r}:S_{+}\rightarrow S_{-}$ is a map that satisfies
\begin{equation}\label{eq:hKrot}
    \mathfrak{r}^{*}g_{-}=g_{+}, \hspace{0.75cm}
    \mathfrak{r}^{*}I_{-}=J_{+}, \hspace{0.75cm} \mathfrak{r}^{*}J_{-}=I_{+}, \hspace{0.75cm} \text{and hence} \hspace{0.75cm}  \mathfrak{r}^{*}K_{-}= - K_{+} \, .
\end{equation}
When such a rotation exists between the asymptotic K3 surfaces $S_\pm$ of two ACyl CY threefolds $X_\pm$, we say that $X_\pm$ satisfy the \textit{Donaldson matching} (or simply the matching) criterion.
\end{definition}

Equivalently, the hyper-K\"ahler rotation  conditions \eqref{eq:hKrot} can be expressed in terms of the K\"ahler forms $\omega_\pm=\omega_{I_\pm}$ and holomorphic $(2,0)$-forms $\Omega_\pm=\omega_{J_\pm}+i\omega_{K_\pm}$ associated with the complex structures $I_\pm$
\begin{equation}\label{eq:hKrot2}
    \mathfrak{r}^{*}\omega_{-}=\operatorname{Re}\Omega_{+},\qquad
    \mathfrak{r}^{*}\operatorname{Re}\Omega_{-}=\omega_{+},\qquad
    \mathfrak{r}^{*}\operatorname{Im}\Omega_{-}=-\operatorname{Im}\Omega_{+}.
\end{equation}

When the matching criterion is fulfilled, we may form a compact $G_2$ manifold $M$ via the following gluing procedure. Identify the cylindrical ends, $T^{2}\times S_{\pm}$, of $M_\pm$ by a diffeomorphism which exchanges the two circle factors of $T^{2}$, and identifies the two K3 surfaces $S_{\pm}$ via a hyper-Kähler rotation $\mathfrak{r}:S_{+}\rightarrow S_{-}$. The exchange of circle factors  guarantees that the resulting  7-manifold $M$ has finite fundamental group. 

Explicitly, let $X_\pm$ be two ACyl CY threefolds that asymptote to $S^{1}\times\mathbb{R}\times S^{1}\times S_{\pm}$ as $t\to \infty$ (cf. Def.~\eqref{def:acyl}). In the region defined by $t\in(T,T+1)$, $T \gg 0$, consider the diffeomorphism 
\begin{equation}\label{eq:glue_diffeo}
    \begin{aligned}
        F: S^{1}\times\mathbb{R}\times S^{1}\times S_{+}
        &\rightarrow S^{1}\times\mathbb{R}\times S^{1}\times S_{-} \\
        (\theta',t,\theta,x)
        &\mapsto (\theta,T+1-t,\theta',\mathfrak{r}(x)).
    \end{aligned}
\end{equation}
With $G_2$ structures on $M_\pm$ given by \eqref{eq:g2prod}, it follows that $F^{*}\varphi_{-}=\varphi_{+}$. 
Consequently, using $F$ we can glue the two manifolds $M_{\pm}$ together to form a TCS manifold 
\[M_{\mathfrak{r}}=M_{+}(T)\cup_{F}M_{-}(T) \, .
\]
This is a smooth compact 7-dimensional manifold which admits a closed $G_{2}$-structure $\varphi_{T,\mathfrak{r}}$ defined by setting its restriction on $M_{\pm}(T)$ equal to $\varphi_{T,\pm}$, as defined by \eqref{eq:g2prod}. 

\begin{theorem}[Theorem 5.34 \cite{2000math.....12189K}, Theorem 3.12 \cite{Corti:2012kd}]
   For sufficiently large $T$, the TCS manifold $M_{\mathfrak{r}}=M_{+}(T)\cup_{F}M_{-}(T)$ admits a torsion-free $G_{2}$ structure within the same cohomology class of $\varphi_{T,\mathfrak{r}}$.
\end{theorem}

From now on, we will refer to the TCS manifold with torsion-free $G_2$ structure as $M$. Note that the topological structure of $M$ depends on the hyper-Kähler rotation chosen to identify the cylindrical ends of $M_\pm$. Thus, topologically distinct $G_2$ manifolds may be constructed from different gluings of the same pair $M_\pm$.

\subsection{ACyl CY threefolds from building blocks}

From the previous section, we know that the TCS construction relies on a pair of ACyl CY threefolds $X_{\pm}$ satisfying the matching criterion. Building blocks are compact, K3-fibred K\"ahler threefolds that allow us to produce such ACyl CY threefolds, by excising a generic fibre. 

We define, as in \cite{Corti:2012kd}, a building block in the following way:
\begin{definition}
\label{def:building_block}
   A compact, Kähler threefold $Z$ is a \textit{building block} if the following conditions are met:
\begin{enumerate}
    \item $Z$ is a fibration 
    \[
    \begin{matrix}
    S & \hookrightarrow & Z \\
    & & \downarrow \pi \\
    & & \mathbb{P}^{1}
    \end{matrix}
    \]
    the generic fibres of which are non-singular K3 surfaces.
    \item The anticanonical class of $Z$ is primitive and equal to the class of the generic fibre 
    \[
    [-K_{Z}]=[S] \, .
    \]
    \item We may pick a smooth and irreducible fibre $S_{0} \in [S]$, such that there is no monodromy upon orbiting around $S_{0}$. We have the natural restriction map
    \[
    \rho:H^{2}(Z,\mathbb{Z}) \rightarrow H^{2}(S_0,\mathbb{Z}) \cong \Lambda
    \]
    where $\Lambda=(-E_{8})^{\oplus2}\oplus U^{\oplus3}$ is the K3 lattice. 
    Denoting the image of $\rho$ by $N$, we demand that the lattice embedding $N\hookrightarrow\Lambda$ is primitive, i.e. $\Lambda/N$ is torsion-free. We call $N$ the polarizing lattice of $Z$.
    \item $H^{3}(Z,\mathbb{Z})$ is torsion free.\footnote{This is only a simplifying condition; see \cite{Braun:2016igl} and \cite{Corti:2012kd} for more discussions. In particular, by Appendix D in \cite{Braun:2016igl}, building blocks from projecting tops have torsion-free cohomology.}
\end{enumerate}  
\end{definition}

\begin{theorem}[Theorem 3.4. of \cite{Corti:2012kd}]
From a building block $Z$, $X=Z\backslash S_{0}$ is an ACyl CY threefold. 
\end{theorem}

For each building block, we have:
\begin{definition}\label{def:NTK_lattices}
Let $Z$ be a building block, with asymptotic K3 fibre $S_{0}$ and restriction map
\begin{equation}
\rho:H^{2}(Z,\mathbb{Z}) \rightarrow H^{2}(S_{0},\mathbb{Z}) \cong \Lambda\;. 
\end{equation}
Then we define
\begin{equation}
\begin{aligned}
    N &= im(\rho) \subseteq \Lambda \; , \\
    T &= N^\perp = \{l \in \Lambda| \langle l,n \rangle = 0 \hspace{0.1cm} \forall n\in N\} \subseteq \Lambda \; , \\
    K &= ker(\rho)/[S_{0}] \; . 
\end{aligned} 
\end{equation}
\end{definition}

\begin{proposition} 
    For a building block $Z$, with lattices $N,K$ as defined above, $K$ obeys
    \begin{equation}
    |K| = h^{1,1}(Z) - |N| - 1 
    \end{equation}
\end{proposition}
\begin{proof} 
This follows from $h^{1,1}(Z) =  |\ker \rho| + |\mbox{im} \rho| = |K| +1 + |N|$.  
\end{proof} 

The intuitive picture here is that $N$ and $K$ distinguish divisor classes on $Z$ according to their behaviour under restriction to the generic K3 fibre. $N$ consists of those classes on $S_{0}$ obtained by restricting divisor classes of $Z$, and therefore inherits the intersection form of the K3 surface. By contrast, $\ker(\rho)$ consists of divisor classes on $Z$ whose restriction to $S_{0}$ is trivial. Since the fibre class $[S_{0}]$ always lies in this kernel, we quotient by it to get $K$. Thus, $K$ measures the additional divisor classes of $Z$ that are invisible on the generic K3 fibre. In the tops construction of building blocks, as we will see in the next section, these classes can be understood in terms of additional components of reducible fibres. For our purposes only the rank of $K$ will be relevant.

\subsection{Cohomology groups of TCS $G_2$ manifolds from building blocks}

Given a pair of building blocks satisfying the matching condition, we can form a 7-dimensional TCS $G_2$ manifold $M$. The cohomology groups of $M$ are \cite{Corti:2012kd}:
\begin{equation}
\begin{split}
H^{0}(M,\mathbb{Z}) &= \mathbb{Z} \\
H^{1}(M,\mathbb{Z}) &= 0 \\
H^{2}(M,\mathbb{Z}) &= N_{+} \cap N_{-} \oplus K_{+} \oplus K_{-} \\
H^{3}(M,\mathbb{Z}) &= \mathbb{Z}[S] \oplus \Lambda/(N_{+} + N_{-})\oplus (N_{-}\cap T_{+}) \oplus (N_{+}\cap T_{-}) \oplus H^{3}(Z_{+}) \oplus H^{3}(Z_{-}) \oplus K_{+} \oplus K_{-} \; , \\
H^{4}(M,\mathbb{Z}) &= H^{4}(S) \oplus (T_{+}\cap T_{-}) \oplus \Lambda / (N_{-}+ T_{+}) \oplus \Lambda / ({N_{+}+ T_{-}}) \oplus H^{3}(Z_{+}) \oplus H^{3}(Z_{-}) \oplus K_{+}^{*} \oplus K_{-}^{*}
\end{split}
\end{equation}

From these formulae we can get the Betti numbers of $M$ by computing the ranks of these Abelian groups:
\begin{equation}\label{eq:betti}
\begin{split}
b_{0}(M) &= 1 \\
b_{1}(M) &= 0 \\
b_{2}(M) &= |N_{+} \cap N_{-}| + |K_{+}| + |K_{-}| \\
b_{3}(M) &= 23 + |N_{+}\cap N_{-}| + |N_{-}\cap T_{+}| + |N_{+}\cap T_{-}| - |N_{+}| - |N_{-}| \\
&\quad + 2h^{1,2}(Z_{+}) + 2h^{1,2}(Z_{-}) + |K_{+}| + |K_{-}|
\end{split}
\end{equation}
The remaining Betti numbers follow from Poincaré duality.
\section{Projecting tops}
\label{sec:proj-top}

In this section, we introduce tops, which can be used to construct building blocks in analogy to how CY hypersurfaces can be constructed from reflexive polytopes \cite{batyrev1993dual,batyrev1994calabiyau}. The reader interested in a thorough introduction to the techniques in toric geometry is directed to \cite{cox2011toric,fulton1993introduction}. After reviewing some basic facts following \cite{Braun:2016igl}, we introduce a classification algorithm. Although many of the things we have to say about tops generalize to arbitrary dimension, we restrict ourselves to four-dimensional tops as they relate to the applications we have in mind.

\subsection{Building blocks from tops}
\label{sec:top-b-blocks}

\begin{definition}\label{def:dualtops}
    A pair of four-dimensional lattice polytopes $(\lozenge,\lozenge^\circ)$ with
     $\lozenge \subset \M$ and $\lozenge^\circ \subset \N$ which satisfy 
    \begin{equation}
    \label{eq:deftops}
    \begin{aligned}
        &\,\,\langle \lozenge, \lozenge^\circ \rangle \ge -1\, ,&  \\
    \langle \lozenge, \nu_e \rangle \ge 0 \; , \;&&
    \langle m_e, \lozenge^\circ \rangle \ge 0 \; ,
        \end{aligned}
    \end{equation}
    are called a \emph{dual pair of projecting tops}. Here, $\N$ and $\M$ are the usual dual toric lattices and $\nu_e = (0,0,0,-1) \in \mathbf{N}$ and $m_e = (0,0,0,1) \in \mathbf{M}$.
\end{definition}

In this definition, we take $\lozenge^\circ$ to be above the plane $F$ perpendicular to $(0,0,0,1)$ and $\lozenge$ to be below. It is customary to refer to both of these as \textit{projecting tops} with the understanding that one might need to invert the fourth coordinate depending on if one wants to talk about a top in the $\N$ or $\M$ lattice. 

\begin{definition}
    For a dual pair of projecting tops $(\lozenge,\lozenge^\circ)$, the polytopes
    \begin{equation}
    \begin{aligned}
    \Delta_F &:= \Diamond \cap F &=& \{ m \in \lozenge | \langle m, \nu_e \rangle = 0 \}\\
                \Delta_F^\circ &:= \Diamond^\circ \cap F &=& \{ \nu \in \lozenge^\circ | \langle m_e, \nu \rangle = 0 \} 
    \end{aligned}
    \end{equation}
    are called the \emph{fibre polytopes} of $\lozenge,\lozenge^\circ$. 
\end{definition}

\begin{proposition}
    For a dual pair of projecting tops, the fibre polytopes $(\Delta_F, \Delta_F^\circ)$ are a reflexive pair of three-dimensional polytopes. 
\end{proposition}

\begin{proof}
    As $(\lozenge,\lozenge^\circ)$ are lattice polytopes, all of their vertices are lattice points in $\M$ or $\N$. By \eqref{eq:deftops} $(\Delta,\Delta_F)$ are faces of $(\lozenge,\lozenge^\circ)$, so are also lattice polytopes. Restricting \eqref{eq:deftops} to the three-dimensional space perpendicular to $\nu_e$ or equivalently $m_e$ therefore proves the statement.
\end{proof}

\begin{proposition}
    For a dual pair of projecting tops $(\Diamond, \Diamond^\circ)$, the projection to the plane $F$ maps $(\Diamond, \Diamond^\circ)$ onto $(\Delta_F,\Delta^\circ_F)$. 
\end{proposition}

\begin{proof}
    Assume that the converse is true, i.e. there is a lattice point $m = (m_F,-k)$ for $k > 0 $ of $\Diamond$ such that $ m_F \notin \Delta_F$. This implies there is a point $\nu_F$ on $\Delta^\circ_F$ such that $\langle \nu_F,m_F \rangle < -1 $. However, this implies that for $\nu = (\nu_F,0) \in \Diamond^\circ$ and $m \in \Diamond$ we have
    \[
        \langle m, \nu \rangle < -1
    \]
    in violation of the condition $\langle \Diamond, \Diamond^\circ \rangle \geq -1$.
\end{proof}

We may think of the projecting tops $(\lozenge,\lozenge^\circ)$ as halves of a suitable pair of four-dimensional reflexive polytopes $(\Delta,\Delta^\circ)$, which is the original framing of the concept \cite{Candelas:1996su}. If $\Delta^\circ$ admits a three-dimensional reflexive subpolytope $\Delta_F^\circ$, the associated family of CY threefold hypersurfaces admits a fibration by K3 surfaces, which are in turn from the family of twofold hypersurfaces defined by the reflexive pair $(\Delta_F,\Delta_F^\circ)$ \cite{Avram:1996pj}. One can then cut $\Delta^\circ$ along $\Delta_F^\circ$ into two non-reflexive four-dimensional polytopes which in \cite{Candelas:1996su} were called \textit{tops}. If these also project onto $(\Delta_F,\Delta^\circ_F)$ then they satisfy the definition of a projecting top as stated above. Typically, $\Delta^\circ_F$ will not be perpendicular to $m_e$, but one can redefine coordinates using $SL(4,\Z)$ for these tops to satisfy our definition above. 

Whereas tops with equal fibre polytopes can in general not be combined into a reflexive polytopes, this indeed holds for projecting tops:
\begin{theorem}\label{thm:philipharaldandrei}
    Let $\lozenge_a$ and $\lozenge_b$ be two projecting tops which share the same fibre polytope, $\Delta_F{}_a = \Delta_F{}_b$. Then 
    \[
        \Delta_{ab} :=\lozenge_a \cup \tilde{\lozenge}_b
    \]
    is a reflexive polytope. Here, $\tilde{\lozenge}_b$ is obtained from $\lozenge_b$ by inverting the fourth coordinate: 
    \[
        \tilde{\lozenge}_b = \{ \Pi m \, |\, m \in \lozenge_b\}\, .
    \]
    where $\Pi = \mbox{diag}(1,1,1,-1)$. Furthermore, the polar dual $\Delta_{ab}^\circ$ contains $\Delta_F^\circ$ as a subpolytope and is composed from the dual tops $\lozenge_a^\circ$ and $\lozenge_b^\circ$. 
\end{theorem}
\proof see \cite{Candelas:2012uu}.  \hfill $\square$

\begin{corollary} \label{cor:projtops}
    A given lattice polytope $\lozenge$ which obeys $\langle \lozenge, \nu_e \rangle\geq 0$
    is a projecting top if and only if $\Delta = \lozenge \cup \tilde{\lozenge}$ is a reflexive polytope. 
\end{corollary}

\begin{proof}
    If $\lozenge$ is a projecting top, it follows from the above theorem that we can combine two copies to form a reflexive polytope. To see the converse, first note that since $\lozenge$ is a lattice polytope, $\Delta_F := \{ m \in \Delta \, | \, \langle m, \nu_e \rangle =0 \}$ must also be a lattice polytope. As $\Delta$ is reflexive, it then follows that $\Delta_F$ is reflexive by restricting the duality relation. $\lozenge$ must be projecting, as otherwise $\Delta$ would fail to be convex. This implies that we can decompose $\Delta^\circ = \lozenge^\circ \cup \tilde{\lozenge}^\circ$ with $(\lozenge,\lozenge^\circ)$ a dual pair of projecting tops. 
\end{proof}

This in particular implies that all projecting tops can be found by slicing a reflexive polytope into two halves. 

\begin{definition}
    For a dual pair of projecting tops $(\lozenge,\lozenge^\circ)$, there is an associated four-dimensional toric variety $\P_\Sigma$ and a three-dimensional hypersurface $Z_{(\lozenge,\lozenge^\circ)}$ which can be constructed as follows. 
    The normal fan $\Sigma_n(\lozenge)$ of the $\M$ lattice top defines a (generally singular) toric variety $\P_{\Sigma_n}$. Let $\Sigma$ be the fan found by refining $\Sigma_n$ using all lattice points on $\lozenge^\circ$ as ray generators. Then $Z_{(\lozenge,\lozenge^\circ)}$ is the hypersurface defined by
    \begin{equation}\label{eq:tophypersurface}
        0 = \sum_{m \in \lozenge} c_m \, z_0^{\langle m , \nu_0\rangle} \prod_{\nu_i \in \lozenge^\circ, \nu_i \neq \nu_0} z_i^{\langle m , \nu_i\rangle + 1}
    \end{equation}
    for complex coefficients $c_m$. Here $z_0$ is the homogeneous coordinate associated to the ray through $\nu_e$, which is the ray of the normal fan dual to the face $\Delta_F$ of $\lozenge$. By the duality relation between $\lozenge,\lozenge^\circ$ the above is a holomorphic polynomial in the homogeneous coordinates. We furthermore denote the divisor of $Z_{(\lozenge,\lozenge^\circ)}$ defined by $z_0 = 0$ by $S_0$. $S_0$ is then a toric Calabi-Yau hypersurface contained in the family defined by the reflexive pair 
    $(\Delta_F,\Delta^\circ_F)$. 
\end{definition}

The construction in terms of tops we have given allows us to derive combinatorial formulas for the Hodge numbers of $Z_{(\lozenge,\lozenge^\circ)}$ using \cite{DK}, and the result is 
\begin{theorem}
Let $Z_{(\lozenge,\lozenge^\circ)}$ be constructed as above. Then we have
\begin{equation}\label{eq:hodgeZ}
    \begin{aligned}
     h^{1,1}(Z_{(\lozenge,\lozenge^\circ)}) & = -4 + \sum_{\Theta^{[3]}<\Diamond} 1 + \sum_{\Theta^{[2]}<\Diamond} \ell^*(\sigma_n(\Theta^{[2]})) + \sum_{\Theta^{[1]}<\Diamond}(\ell^*(\Theta^{[1]})+1)\ell^*(\sigma_n(\Theta^{[1]}))\\
     h^{2,1}(Z_{(\lozenge,\lozenge^\circ)}) & = 
     \ell(\Diamond) - \ell(\Delta_F) + \sum_{\Theta^{[2]} < \Diamond} \ell^*(\Theta^{[2]})\cdot \ell^*(\sigma_n(\Theta^{[2]})) - \sum_{\Theta^{[3]} < \Diamond}\ell^*(\Theta^{[3]})
\end{aligned}
\end{equation}
Here $\Theta^{[k]}$ denotes $k$-dimensional faces of $\lozenge$, $\ell(\Theta)$ counts lattice points on a polyhedron $\Theta$ and $\ell^*(\Theta)$ counts lattice points in the relative interior of a polyhedron $\Theta$. For any face $\Theta^{[k]}$ of $\lozenge$, there is an associated cone $\sigma_n(\Theta^{[k]})$ in the normal fan $\Sigma_n(\lozenge)$, and $\ell^*(\sigma_n(\Theta^{[k]}))$ counts lattice points on $\lozenge^\circ \cup \nu_e$ contained in the relative interior of $\sigma_n(\Theta^{[k]})$.\\

\noindent
As a result of polar duality, the terms appearing in $ h^{1,1}(Z_{(\lozenge,\lozenge^\circ)})$ can be rewritten in the following way:
\begin{itemize}
    \item[i)]   As the facets of $\Diamond$ except $\Delta_F$ are in one-to-one correspondence with the vertices of $\Diamond^\circ$ we have $\sum_{\Theta^{[3]}<\Diamond} 1 = 1 + \sum_{\Theta^{\circ[0]}<\Diamond^\circ} 1 $.
    \item[ii)] The interior points to normal cones of two-dimensional faces $\Theta^{[2]}$ of $\Diamond$ are either 
    \begin{itemize}
        \item  interior points to edges $\Theta^{\circ [1]}$ of $\Diamond^\circ$ which are not edges of $\Delta^\circ_F$ 
        \item interior points to edges $\Theta^{\circ [1]}$ of $\Diamond^\circ$ which are edges of $\Delta^\circ_F$ that are non-vertically embedded
    \end{itemize}
    \item[iii)] The interior points to normal cones of one-dimensional faces $\Theta^{[1]}$ of $\Diamond$ are either
    \begin{itemize}
        \item  interior points to two-dimensional faces $\Theta^{\circ [2]}$ of $\Diamond^\circ$ 
        \item interior points to edges $\Theta^{\circ [1]}$ of $\Diamond^\circ$ which are edges of $\Delta^\circ_F$ that are vertically embedded
    \end{itemize}
\end{itemize}
Here, a one-dimensional face of $\Delta^\circ_F$ is called vertically embedded if all two-dimensional faces (except $\Delta^\circ_F$) that contain it as a boundary are perpendicular to the place containing $\Delta^\circ_F$. 
\end{theorem}

\begin{proof}
    See \cite{Braun:2016igl}.
\end{proof}

We now turn to the polarizing lattices:
\begin{theorem}\label{thm:Nlatticedetails}
    The image $N_{(\lozenge,\lozenge^\circ)}$ of $\rho: H^2(Z_{(\lozenge,\lozenge^\circ)},\mathbb{Z}) \rightarrow H^2(S_0,\mathbb{Z})$ is given by
    \begin{equation}
        \left[\bigoplus_{\nu_i = \, \mbox{\scriptsize vertex of} \,\Delta^\circ_F} \rho(D_i)\right]
        \left[\bigoplus_{\mbox{\scriptsize nvb}\, \Theta^{\circ[1]}_F \in \Delta^\circ_F}
        \bigoplus_{\nu_i \in^* \Theta^{\circ[1]}_F}
        \rho(D_i)\right]
         \left[\bigoplus_{\mbox{\scriptsize vb}\, \Theta^{\circ[1]}_F \in^* \Delta^\circ_F} 
         A_{\ell^*(\Theta^{\circ[1]}_F)}^{\ell^*(\Theta^{\circ[1]}_F)+1}\right] /LR
    \end{equation}
    where $LR$ are the linear relations inherited from the ambient toric variety and $vb$ ($nvb$) stands for vertically embedded (non-vertically embedded). On this lattice, there is an inner form $I_N$ which can be described as follows 
    \begin{itemize}
        \item For each vertex $\nu_i = \Theta^{\circ [0]}_F$ of $\Delta_F^\circ$, we have 
        $\rho(D_i)\cdot \rho(D_i) = 2\ell^*(\Theta^{[2]}_F) - 2 $, where $\Theta^{[2]}_F$ is dual to $\Theta^{\circ [0]}_F$ under the polar duality between $\Delta^\circ_F$ and $\Delta_F$. If two vertices $\nu_i$ and $\nu_j$ are connected by a one-dimensional face $\Theta^{\circ [1]}_F$ without interior points,  $\rho(D_i)\cdot \rho(D_j) = 1 +\ell^*(\Theta^{[1]}_F)$ where again $\Theta^{[1]}_F$ is dual to $\Theta^{\circ [1]}_F$. 
        
        \item Interior points $\nu_i$ of a non-vertically embedded edge $\Theta^{\circ [1]}_F$ correspond to a collection of $1 + \ell^*(\Theta^{[1]}_F)$ disjoint $\P^1$s on $S_0$ which sit inside an irreducible divisor of $Z$. Correspondingly, $\rho(D_i)\cdot \rho(D_i) = -2(1 + \Theta^{[1]}_F)$. For any two neighbouring such points $\nu_i$ and $\nu_j$ we have $\rho(D_i) \cdot \rho(D_j)=1 + \ell^*(\Theta^{[1]}_F)$. 
    
        \item  Interior points $\nu_i$ of a vertically embedded edge $\Theta^{\circ [1]}_F$ correspond to a collection of $1 + \ell^*(\Theta^{[1]}_F)$ disjoint $\P^1$s on $S_0$ each of which sits inside a different irreducible divisor $D_i^\alpha$ of $Z$. Correspondingly, we have that $\rho(D_i^\alpha)\cdot \rho(D_i^\beta) = -2 \delta^{\alpha \beta}$ and $\rho(D_i^\alpha)\cdot \rho(D_j^\beta]) = \delta^{\alpha \beta}$ if $\nu_i$ and $\nu_j$ are neighbouring points. Hence the interior points to such an edge give rise to $1 + \ell^*(\Theta^{[1]}_F)$ copies of the $A_{\ell^*(\Theta^{\circ[1]})}$ lattice. 
    
        \item Finally, $\rho(D_i)$ for $\nu_i = \Theta^{\circ[0]}$ a vertex of $\Delta^\circ_F$ will only have a non-zero inner form with divisors originating from neighbouring points on edges connected to $\Theta^{\circ[0]}$. If $\nu_j$ is inside a non-vertically embedded edge $\Theta^{\circ[1]}$ we have $\rho(D_i) \cdot \rho(D_j) = 1 + \ell^*(\Theta^{[1]}_F)$. If $\nu_j$ is inside vertically embedded edge $\Theta^{\circ[1]}$ we have $\rho(D_i) \cdot \rho(D_j^\alpha) = 1$.
    \end{itemize}
    All other products vanish. The inner form as described is singular, but becomes non-singular and of signature $(1,|N_{(\lozenge,\lozenge^\circ)}|-1)$ once one quotients by the linear relations of the ambient toric variety. For all points $\nu_i$ except those interior to non-vertically embedded edges, we have that $D_i$ is the restriction of the associated toric divisor $\mathcal{D}_i$. For $\nu_i$ interior to a vertically embedded edge, we have that $\sum_\alpha D_i^\alpha =  \mathcal{D}_i$. 
\end{theorem}

\begin{proof}
    The divisors spanning $N_{(\lozenge,\lozenge^\circ)}$ are found from toric divisors associated with lattice points $\nu_{i,F}$ on $\Delta^\circ_F$, together with information on the topology of the associated divisors on $Z_{(\lozenge,\lozenge^\circ)}$. Using adjunction, the self-intersection of any irreducible curve $D$ of genus $g$ on a K3 surfaces obeys $D^2 = -2 + 2g$, and the mututal intersections can be found using toric stratification. See \cite{Braun:2016igl} for details. 
\end{proof}

\begin{corollary}
    The rank of $N_{(\lozenge,\lozenge^\circ)}$ is given by
    \begin{equation}
        |N_{(\lozenge,\lozenge^\circ)}| = \ell^1(\Delta_F^\circ) - 3 + \sum_{\mbox{\scriptsize vb}\, \Theta^{\circ [1]}_F} \ell^*(\Theta^{\circ [1]}_F) \ell^*(\Theta^{[1]}_F)
    \end{equation}
    where $ \ell^1(\Delta_F^\circ)$ counts points on the one-skeleton of $\Delta^\circ_F$. 
\end{corollary}

\begin{proof}
    This follows from the above theorem by noting that there are three independent linear relations to mod out by. 
\end{proof}

\begin{theorem}
    We have 
    \begin{equation}
        |K(Z_{(\lozenge,\lozenge^\circ)})| = h^{2,1}(Z_{(\lozenge^\circ,\lozenge)})
    \end{equation}
\end{theorem}

\begin{proof}
    See \cite{Braun:2017ryx}.
\end{proof}

This relation is foundational for the use of tops in the context of mirror symmetry for TCS $G_2$ manifolds.

Finally, we connect the hypersurfaces $Z_{(\lozenge,\lozenge^\circ)}$ to TCS building blocks
\begin{theorem}
     For a dual pair of projecting tops $(\lozenge,\lozenge^\circ)$,  the associated threefold $Z_{(\Diamond,\Diamond^\circ)}$ is a building block. 
\end{theorem}
\begin{proof}
Let $Z=Z_{(\lozenge,\lozenge^\circ)}$. We verify the defining properties of a building block given in \ref{def:building_block}.

By construction, an appropriate refinement of $\Sigma_{n}$ yields a smooth threefold $Z$ equipped with a K3 fibration $\pi:Z\rightarrow\mathbb{P}^1$. In particular, the divisor $S_{0}$ obtained by setting $z_{0}=0$ is a fibre of $\pi$, with divisor class $[S_{0}]=D_{0}$. The restriction of the defining hypersurface equation to $z_{0}=0$ is the anticanonical K3 hypersurface associated with the reflexive pair $(\Delta_{F},\Delta_{F}^{\circ})$, and hence
$S_{0}$ is smooth for generic coefficients.
    
The anticanonical class of the ambient toric variety is $D_{0}+\sum_{i} D_{i}$, while the hypersurface $Z$ has class $\sum_{i} D_{i}$. The adjunction formula therefore gives
\[
    -K_{Z} = D_{0}|_{Z} = [S_{0}].
\]
Moreover, the fibre class is primitive, as established in \cite{Braun:2016igl}.
It remains to verify the primitivity of the polarizing lattice $N$ and the torsion-freeness of $H^3(Z,\mathbb{Z})$.

The lattice $N$ is the orthogonal complement in $\operatorname{Pic}(S_0)$ of the sublattice $L$ generated by differences $D_i^\alpha-D_i^\beta$ of irreducible components of toric divisors which do not extend independently to divisors on $Z$
\[
    N=L^\perp\cap\operatorname{Pic}(S_0).
\]
Since the orthogonal complement of any sublattice of an integral lattice is primitive, $N$ is primitively embedded in $\operatorname{Pic}(S_0)$.
Furthermore, the Picard lattice of a K3 surface is primitively embedded in $H^2(S_0,\mathbb Z)\cong\Lambda$.
By transitivity of primitive embeddings, we conclude that $N\hookrightarrow\Lambda$ is primitive.

Finally, the torsion-freeness of $H^3(Z,\mathbb Z)$ for threefolds constructed from projecting tops was established in \cite{Braun:2016igl}, using the combinatorial description of torsion for toric hypersurfaces.
Thus $Z$ satisfies all the defining properties of a building block.
\end{proof}

Please see Appendix \ref{sec:top_example} for an example of computing the $N$ lattice for a given top polytope.

\subsection{Classification of projecting tops}
\label{sec:top-class}

As we can combine any two four-dimensional projecting tops $ \lozenge_1^\circ$ and $ \lozenge_2^\circ$ with the same fibre polytopes $\Delta_F^\circ$ to get a four-dimensional reflexive polytope, and there are finitely many reflexive four-dimensional polytopes, it follows that there are only finitely many projecting tops for a given $\Delta_F^\circ$. We can classify these by emulating the approach taken in the classification of reflexive polytopes \cite{Kreuzer:1995cd,Kreuzer:1998vb,Kreuzer:2000xy}. Here, the key idea was to construct the set of maximal polytopes such that every reflexive polytope is a subpolytope of one of the maximal ones and to check reflexivity for the finite set of subpolytopes. As maximal reflexive polytopes are the polar duals of minimal reflexive polytopes, defined to be those reflexive polytopes that do not contain any other reflexive polytopes, it is sufficient to know the set of minimal reflexive polytopes. 

\begin{definition}
A projecting top over $\Delta_{F}$ is called \emph{F-minimal} if it contains no other projecting top over $\Delta_{F}$. 
\end{definition}

\begin{definition}
A projecting top over $\Delta_{F}$ is called \emph{F-maximal} if it isn't contained in any other projecting top over $\Delta_{F}$.
\end{definition}

\begin{proposition}\label{prop:minmax}
The dual of a F-maximal projecting top is a F-minimal projecting top. 
\end{proposition}

\begin{proof}
Let $\Diamond$ be an F-maximal projecting top. This means we cannot find any other top $\Diamond'$ such that $\Diamond \subset \Diamond'$. Dualizing this relation gives $\Diamond^\circ \supset \Diamond'^\circ$, so that we can conclude that there cannot be any such $\Diamond'^\circ$, i.e. $\Diamond^\circ$ is F-minimal. 
\end{proof}

\begin{lemma}\label{lem:reflpoly}
For a given fibre polytope $\Delta_F$,
\begin{equation}
    \Delta_\nu := \left\{(\Delta_F,0) \cup (\nu,1) \cup (\nu,-1)\right\}_{conv}\, .
\end{equation}
is a reflexive polytope for any $\nu \in \Delta_F$.
\end{lemma}

\begin{proof}
To see this, it suffices to show that the unique lattice point $m$ determined by 
\begin{equation}\label{eq:facetvertexduality}
\langle \Theta^{[3]},m \rangle = -1 \, ,
\end{equation}
i.e. the vertex dual to any facet $\Theta^{[3]}$ of $\Delta_\nu$, is a lattice point. By construction, the facets of $\Delta_\nu$ are all of the form 
\[
     \Theta^{[3]} = \left((\Theta^{[2]}_F,0),(\nu,\pm 1)\right)
\]
where $\Theta^{[2]}_F$ is any two-dimensional face of $\Delta_F$. For such a facet, the dual vertex has the form $(m_F,k)$ where by \eqref{eq:facetvertexduality} we must have
\[
    \langle (\Theta^{2}_F, 0), (m_F,k) \rangle = -1 \, ,
\]
and 
\[
    \langle (\nu, \pm 1), (m_F,k) \rangle = -1 \, .
\]
The first relation has a unique solution: $m_F$ is the dual vertex $\Theta^{\circ [0]}_F$ of $\Theta^{[2]}_F$ under the polar duality between $\Delta_F$ and $\Delta_F^\circ$. The second relation then implies 
\[
    \langle \nu,\Theta^{\circ [0]}_F \rangle \pm k = -1 
\]
which means $k$ must be an integer. Hence, any vertex $m$ of $\Delta_\nu^\circ$ is a lattice point, so that $\Delta_\nu^\circ$ is a lattice polytope, which implies that $\Delta_\nu$ is reflexive.
\end{proof}

\begin{theorem}\label{thm:allmintops}
The F-minimal projecting tops for a given fibre polytope $\Delta_F$, are all of the form
\begin{equation}
    \Diamond_\nu := \left\{(\Delta_F,0) \cup (\nu,-1) \right\}_{conv}
\end{equation}
where $\nu\in\Delta_F$, i.e we can form all projecting tops by lowering a single point of $\Delta_F$ to height $-1$.
\end{theorem}

\begin{proof}
By Lemma \ref{lem:reflpoly} $\Diamond_\nu \cup \tilde{\Diamond}_\nu$ is a reflexive polytope, so that Theorem \ref{thm:philipharaldandrei} implies that $\Diamond_\nu$ is a projecting top. There cannot be any projecting tops over the same $\Delta_F$ contained in $\Diamond_\nu$ as it has a unique point outside of $\Diamond_\nu \cup F$. Furthermore, there cannot be any other F-minimal projecting tops as any top over $\Delta_F$ necessarily contains a point of the form $(\nu,-1)$ and hence one of the $\Diamond_\nu$. 
\end{proof}

\begin{definition}\label{def:equiv_tops}
Two tops $\Diamond^\circ_a$ and $\Diamond^\circ_b$ with the same fibre polytope $\Delta^\circ_F$ are called \textit{equivalent} if there is an automorphism $\alpha \in GL(3,\Z)$ of $\Delta^\circ_F$ such that
\begin{equation}
\begin{pmatrix}
    \alpha & 0 \\
    0 & 1
\end{pmatrix}
\Diamond^\circ_a = \Diamond^\circ_b.
\end{equation}
\end{definition}

Two toric varieties are isomorphic if their defining fans are related by a lattice automorphism. In the construction of building blocks from projecting tops, the ray generated by $(0,0,0,-1)$ is distinguished and must therefore be preserved by any isomorphism. Moreover, the cones containing this ray identify the toric subvariety associated with the fibre polytope $\Delta_F^\circ$. Consequently, an isomorphism preserving the fibration must also preserve the fibre hyperplane and induce an automorphism of $\Delta_F^\circ$.
Such isomorphisms must take the form
\[
    \begin{pmatrix}
        \alpha & 0 \\
        0 & 1
    \end{pmatrix}
\]
with $\alpha \in GL(3,\Z)$ an automorphism of $\Delta^\circ_F$.

We can now put all of this together, using also the fact that every subtop of a projecting top over the same fibre polytope is also projecting, to describe the following algorithm for a classification of projecting tops over a given fibre polytope $\Delta_F^\circ$:

\begin{algorithm}[H]
\caption{Classification of projecting tops over a fixed fibre polytope $\Delta_F^\circ$}
\begin{algorithmic}[1]
\Require A reflexive fibre polytope $\Delta_F^\circ$
\State Compute the dual fibre polytope $\Delta_F$.
\State Determine all inequivalent $F$-minimal projecting tops $\{\Diamond_a\}$ over $\Delta_F$ using Theorem~\ref{thm:allmintops}.
\State Compute the dual tops $\{\Diamond_a^\circ\}$, which are the inequivalent $F$-maximal tops over $\Delta_F^\circ$.
\ForAll{$F$-maximal tops
\[
\Diamond_a^\circ = \operatorname{Conv}\!\left(\bigcup_{k=1}^{N} \left\{(\nu_k,0),(\nu_k,H_a^k)\right\}\right)
\] for $\nu_k\in\Delta_F^\circ$}           
    \ForAll{$(h_1,\ldots,h_N)\in\prod_{k=1}^{N}\{0,\ldots,H_a^k\}$}
        \State Construct
        \[
        \Diamond_\mathbf{h}^\circ = \operatorname{Conv}\!\left(\bigcup_{k=1}^{N} \left\{(\nu_k,0),(\nu_k,h_k)\right\}\right)
        \]
        \[
        P_\mathbf{h} = \operatorname{Conv}\!\left(\{(0,0,0,-1)\}\cup\bigcup_{k=1}^{N} \left\{(\nu_k,0),(\nu_k,h_k)\right\}\right)
        \]        
        \If{$\Call{IsReflexive}{P_{\mathbf{h}}}$}
            \State $\mathcal{T}\gets
            \mathcal{T}\cup\{\Diamond_\mathbf{h}^\circ\}$
        \EndIf
    \EndFor
\EndFor
\State Remove equivalent tops from $\mathcal T (\Delta_F^\circ)$ using Definition \ref{def:equiv_tops}.
\State \Return $\mathcal T (\Delta_F^\circ)$, the resulting set of inequivalent projecting tops over $\Delta_F^\circ$.
\end{algorithmic}
\end{algorithm}

\begin{figure}[h]
\centering
\begin{subfigure}[t]{0.45\linewidth}
    \centering
    \includegraphics[width=\linewidth]{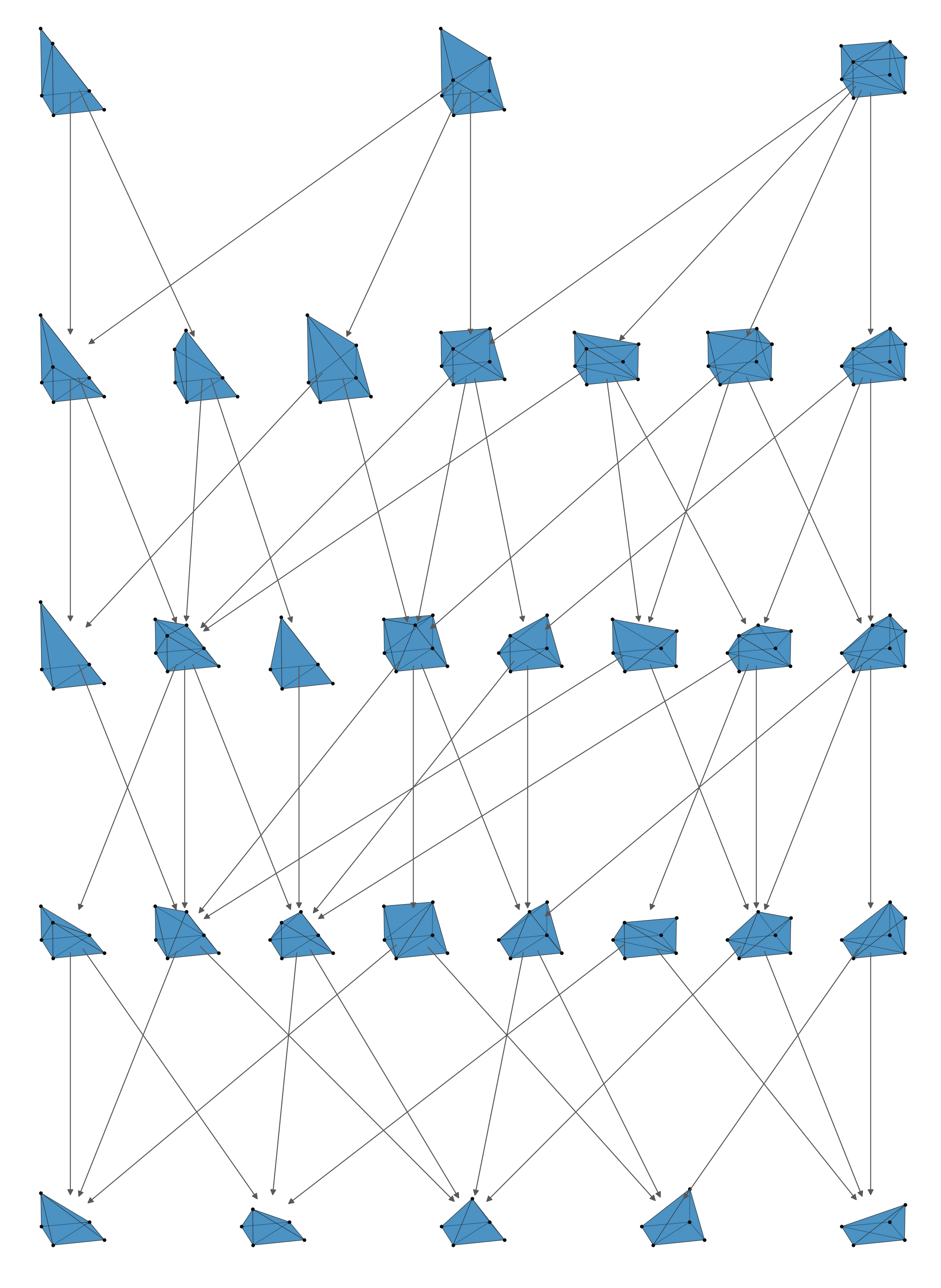}
    \caption{Before equivalence check.}
\end{subfigure}\hfil
\begin{subfigure}[t]{0.3\linewidth}
    \centering
    \includegraphics[width=\linewidth]{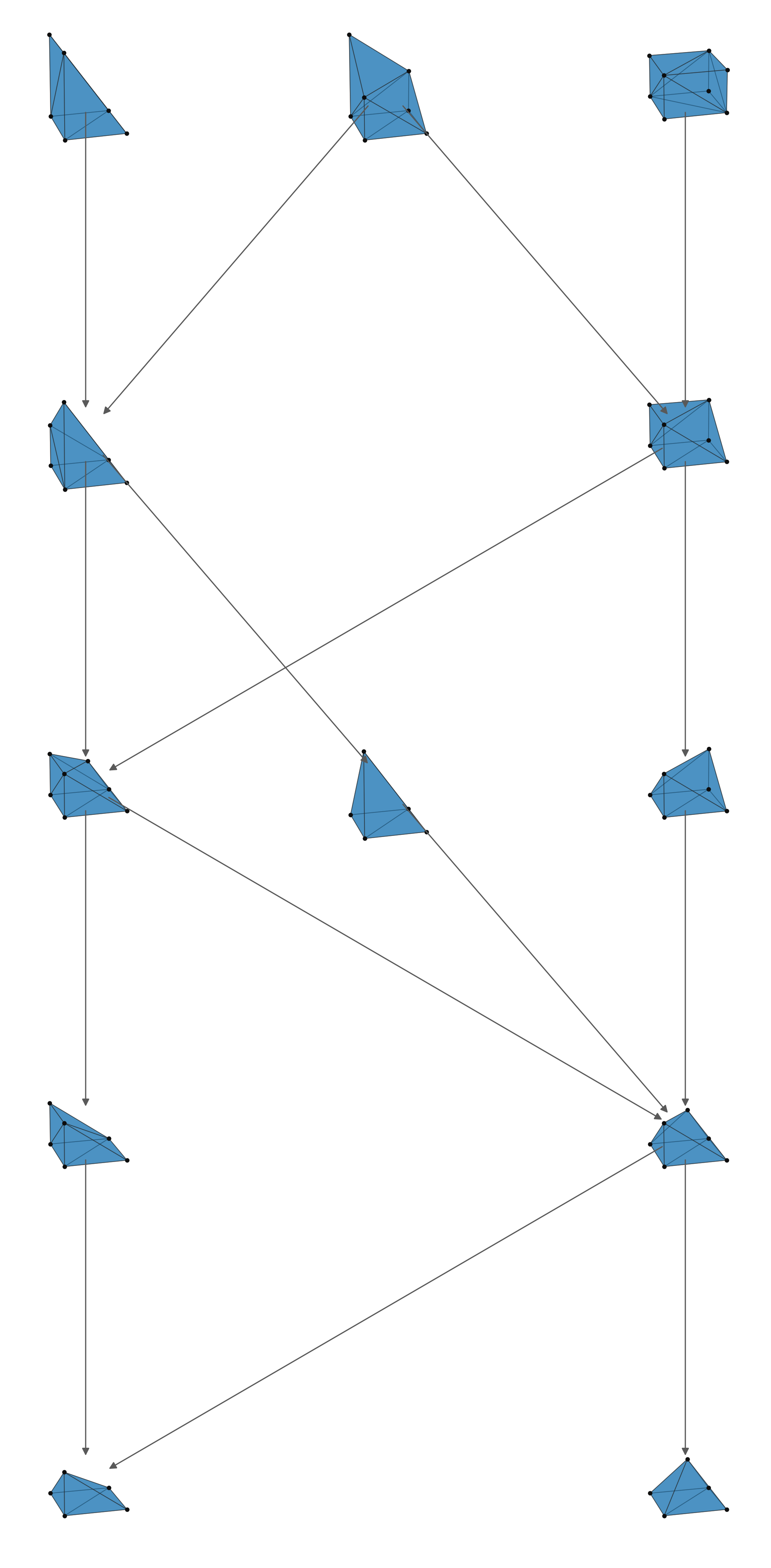}
    \caption[b]{Unique}
    \label{}
 \end{subfigure}
\caption{Inclusion diagram of three-dimensional tops, generated using Algorithm 1 starting from the two-dimensional reflexive fibre polytope defined in \eqref{eq:ex_2d_fiber}.}
\label{fig:tops_tree}
\end{figure}

To illustrate Algorithm 1, Figure \ref{fig:tops_tree} shows the set of projecting tops and their inclusions over the fibre polytope defined as\footnote{For presentation purposes we work in one lower dimension where $\Delta_F^\circ$ is a two-dimensional reflexive polytopes and the tops are three-dimensional.} 
\begin{equation}
\label{eq:ex_2d_fiber}
\Delta_F^\circ=\operatorname{Conv}\bigl\{(0,1),(1,0),(-1,0),(0,-1)\bigr\}.
\end{equation}
Each node represents a top polytope, with the $F$-maximal tops at the highest level. A directed edge connects a top to an immediate subtop with transitive inclusions omitted. 

\subsection{Dataset of projecting tops}
\label{sec:top-data}

Following Algorithm 1, we generate all projecting tops starting from the 899 three-dimensional reflexive polytopes $\Delta_{F}^{\circ}$ in the classification of Kreuzer and Skarke \cite{Kreuzer:1998vb} that contain no interior points in their facets\footnote{100 out of these 899 polytopes additionally contain no interior points to edges meaning that they give rise to smooth toric Fano threefolds.}. Each such top defines a building block whose K3 fibres are anticanonical hypersurfaces in a semi-Fano threefold (see Section \ref{sec:orthogonal_matching} for the definition of semi-Fano and discussion on the significance for the matching problem).

\begin{figure}
    \centering
    \includegraphics[width=\linewidth]{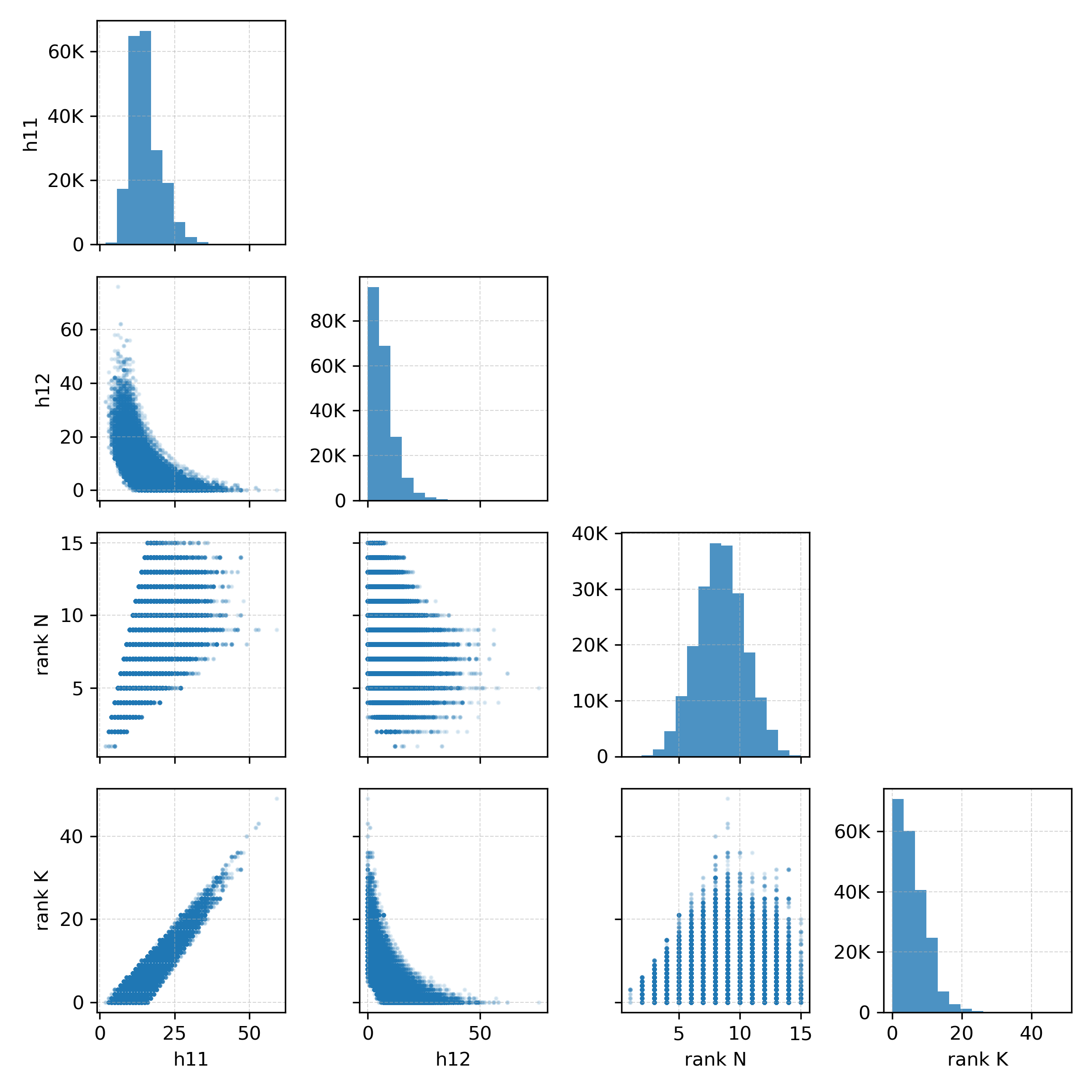}
    \caption{Distribution plots for the Hodge numbers, rank of $N$ and rank of $K$ lattice of the complete dataset of 207,765 projecting tops corresponding to semi-Fano building blocks.} 
    \label{fig:tops_corner}
\end{figure}

The classification yields a total of 207,765 inequivalent projecting tops. For each quadruple 
\[
\{\Diamond^{\circ},\Diamond,\Delta_{F}^{\circ},\Delta_{F}\}
\]
we compute the lattice-theoretic and topological invariants, namely the inner form matrix $I_{N}$ of the lattice $N$, the rank of the $K$ lattice and the Hodge numbers $h^{1,1}$ and $h^{1,2}$ of the associated building block. 
The resulting dataset is therefore
\begin{equation}\label{eq:dataset}
\mathcal{D} = \{ \Diamond^{\circ}_{i},\Diamond_{i},\Delta_{F_{i}}^{\circ},\Delta_{F_{i}}, I_{N_{i}}, |K_{i}|,h^{1,1}_{i},h^{1,2}_{i} \}_{i\in1,...,207765}.
\end{equation}
The distribution of $|N|,|K|,h^{1,1},h^{1,2}$ for the set of building blocks is shown in Figure \ref{fig:tops_corner}.

The complete dataset is publicly available on \href{https://huggingface.co/TCSG2tops}{HuggingFace}. In addition to the application in the construction of TCS $G_{2}$ manifolds, it provides a large catalogue of ACyl CY threefolds together with their associated polarizing lattices and topological data which may be of independent interest. 

In this paper, we follow Kreuzer and Skarke and classify projective tops as polytopes, without counting the possible triangulations. As mentioned in Section \ref{sec:top-class}, the construction of a building block from a projecting top requires a suitable crepant refinement $\Sigma \rightarrow \Sigma_n(\lozenge)$ of the normal fan, corresponding to a fine regular star triangulation of $\operatorname{Conv}(\lozenge^\circ\cup\{\nu_0\})$. Such triangulations are generally not unique, and difference choices can give rise to topologically distinct toric varieties and potentially different building blocks. Constructing all admissible triangulations would provide a natural extension of our dataset $\mathcal{D}$, yielding a much larger collection of building blocks. 

The extent to which different resolutions can increase the number of building blocks is illustrated in \cite{Corti:2012kd}. Here the authors enumerated the projective crepant resolutions of the three-dimensional reflexive polytopes, obtaining $526{,}230$ non-isomorphic smooth toric semi-Fano threefolds, of which $435{,}459$ are rigid and hence represent distinct deformation types. In particular, they fond that $246{,}422$ rigid semi-Fano threefolds arising from resolutions of just $11$ reflexive polytopes give rise to building blocks that can be matched, via primitive perpendicular gluing (see Section \ref{sec:orthogonal_matching} for details on perpendicular gluing), with those obtained from $17$ rank-one Fano, 36 rank-two Fano and at least $150$ rank-two semi-Fano threefolds. This yielded over $50$ million matching pairs. 

Whilst the enumeration of toric semi-Fano threefolds in \cite{Corti:2012kd} is extensive, their construction of these $50$ million matching pairs considers only a small subset of the $4{,}319$ three-dimensional reflexive polytopes in the Kreuzer--Skarke database. We extend this by considering all $899$ reflexive polytopes associated with toric semi-Fano threefolds. An enumeration of admissible triangulations of projecting tops would enlarge our dataset $\mathcal{D}$, and in fact we expect the proliferation of refinements to be even larger than those considered in \cite{Corti:2012kd} since we are dealing with larger polytopes. We leave this for future work.
\section{Matching}
\label{sec:matching}

Recall from Section \ref{sec:TCS} that the matching condition for a pair of building blocks $(Z_\pm,S_\pm)$ is the existence of a hyper-K\"ahler rotation $\mathfrak{r}:S_+\rightarrow S_-$ between their asymptotic K3 surfaces, relating the K\"ahler forms $\omega_\pm$ and holomorphic two-forms $\Omega_\pm$ on $S_\pm$ according to \eqref{eq:hKrot2}. Given two building blocks, determining whether such a map exists, and classifying all possible inequivalent matchings, is a difficult problem in general. 

In \cite{Corti:2012kd}, the authors construct a large number of matching pairs of building blocks. A key ingredient in producing these examples is the construction of building blocks from semi-Fano threefolds and \emph{orthogonal gluing}, in which the polarizing lattices $N_\pm$ are primitively embedded into the K3 lattice $\Lambda$ in such a way that facilitates the existence of a hyper-K\"ahler rotation. We begin by reviewing this construction and the deformation theoretic results on which it relies. We then establish conditions under which orthogonal gluing can be applied to building blocks constructed  from projecting tops, allowing us to identify matching pairs within our dataset. Finally, we discuss necessary conditions for the existence of more general \emph{skew} (i.e. non-orthogonal) matchings.

\subsection{Orthogonal matching with building blocks of semi-Fano type}
\label{sec:orthogonal_matching}

A key ingredient in the approach of \cite{Corti:2012kd} is an extension of Beauville's results \cite{beauville2004fano} concerning the moduli of K3 surfaces arising as smooth anticanonical divisors in Fano threefolds. To describe this result, we first recall the definitions of weak Fano and semi-Fano threefolds.

\begin{definition}
A \textit{weak Fano} threefold is a non-singular projective complex threefold $Y$ whose anticanonical bundle $-K_Y$ is nef and big. Equivalently,
\[
    -K_Y\cdot C\geq 0
\]
for every effective curve $C\subset Y$, and
\[
    (-K_Y)^3>0.
\]
\end{definition}

Note that the nef condition is weaker than ampleness, which by Kleiman's criterion requires $-K_Y$ to have strictly positive intersection with every non-zero class in the closure of the cone of effective curves. In particular, a weak Fano threefold may contain curves $C$ for which $-K_Y\cdot C=0$, whereas this cannot occur for a Fano threefold.

For a weak Fano threefold $Y$, consider the anticanonical ring
\[
    R(Y,-K_Y):=\bigoplus_{n\geq 0}H^0(Y,-nK_Y).
\]
The \textit{anticanonical model} of $Y$ is defined by
\[
    X:=\operatorname{Proj}R(Y,-K_Y),
\]
and the corresponding map
\[
    \varphi:Y\longrightarrow X
\]
is called the \textit{anticanonical morphism}.
$X$ is a Fano threefold with at worst Gorenstein canonical singularities and $\varphi$ is a crepant resolution of $X$. It contracts precisely those curves $C$ for which $-K_Y\cdot C=0$.

\begin{definition}
A weak Fano threefold is \textit{semi-Fano} if its anticanonical morphism is semi-small, i.e. it only contracts divisors to curves or curves to points and not divisors to points. 
\end{definition}

For toric threefolds, there is a simple criterion for semi-Fano:
\begin{proposition}[Lemma 8.14 of \cite{CHNP12}]
Let $\P_\Sigma$ be a toric semi-Fano threefold, and let $\Delta^\circ$ denote the convex hull of the primitive generators of the rays of $\Sigma$. Then $\Delta^\circ$ is a three-dimensional reflexive lattice polytope whose facets contain no interior lattice points. If, in addition, the edges of $\Delta^\circ$ contain no interior lattice points, so that the only lattice points of $\Delta^\circ$ are its vertices and the origin, then $\P_\Sigma$ is Fano.
\end{proposition}
The idea of excluding lattice points interior to facets can be understood from the anticanonical morphism. The fan of a smooth toric weak Fano threefold $\P_\Sigma$ gives a projective crepant refinement of the fan associated with the reflexive polytope $\Delta^\circ$. A lattice point lying strictly in the interior of a facet corresponds to a toric divisor that is contracted to a point by the anticanonical morphism. Hence, in this case the anticanonical morphism is not semi-small. 

To formulate the matching problem, we now introduce some terminology from the theory of K3 surfaces. Recall that the second integral cohomology of any K3 surface $S$, equipped with its intersection form, is isometric to the K3 lattice
\[
    \Lambda= (-E_8)^{\oplus2} \oplus U^{\oplus3}.
\]
A \textit{marking} of $S$ is a choice of isometry
\[
    h:H^2(S,\mathbb{Z})\rightarrow\Lambda.
\]
The complex structure of $S$ determines the one-dimensional subspace
\[
    H^{2,0}(S)=\mathbb{C}\Omega\subset H^2(S,\mathbb{C}),
\]
called its \textit{period}. Since $\Omega$ is defined only up to multiplication by a non-zero complex number, a marking determines a \textit{period point} 
\[
    [h(\Omega)]\in\mathbb{P}(\Lambda\otimes\mathbb{C}).
\]
The intersection form on $\Lambda$ satisfies
\[
    (h(\Omega),h(\Omega))=0,
    \qquad
    (h(\Omega),h(\overline{\Omega}))>0,
\]
and hence the period point lies in the \textit{Griffiths domain}
\begin{equation}\label{eq:griffithsD}
D_0:= \left\{
[\sigma]\in\mathbb{P}(\Lambda\otimes\mathbb{C})
\middle|
(\sigma,\sigma)=0, (\sigma,\overline{\sigma})>0
\right\}.
\end{equation}

Now let $Y$ be a semi-Fano threefold and $S\subset Y$ a smooth anticanonical K3 divisor. Restriction of divisor classes defines a lattice
\begin{equation}
    N:=\operatorname{im}\left(
    H^2(Y,\mathbb{Z})\rightarrow H^2(S,\mathbb{Z})
    \right)\subseteq\operatorname{Pic}(S).
\end{equation}
Choosing a marking identifies $N$ with a primitive sublattice of $\Lambda$. Since the classes in $N$ are of type $(1,1)$, they are orthogonal to the holomorphic two-form. The period point therefore lies in the restricted Griffiths domain
\begin{equation}\label{eq:griffithsDres}
D_N:=
\left\{
[\sigma]\in\mathbb{P}(N^\perp\otimes\mathbb{C})
\middle|
(\sigma,\sigma)=0,
(\sigma,\overline{\sigma})>0
\right\}.
\end{equation}

The question we now ask ourselves is which periods in $D_N$ can actually be realized by anticanonical K3 divisors in semi-Fano threefolds? For a fixed threefold $Y$, varying $S$ within $|-K_Y|$ need not realize a generic period in $D_N$. Allowing $Y$ itself to vary within a suitable deformation family enlarges the set of realizable periods.

\begin{proposition}[Proposition 6.9 of \cite{CHNP12}; Proposition 6.15 of \cite{Corti:2012kd}]
\label{prop:griffiths_vs_alg}
Let $\mathcal{Y}$ be a deformation family of $N$-polarized semi-Fano threefolds, such that for $Y\in\mathcal{Y}$ a member of the family, $S\subset Y$ a smooth anticanonical K3 divisor and $h:H^{2}(S,\mathbb{Z})\rightarrow\Lambda$ a marking, the restriction $\text{Pic}(Y)\rightarrow H^{2}(S,\mathbb{Z})$ of divisor classes is equivalent to the primitive embedding $N\hookrightarrow\Lambda$.
Then there exist a subset $U_{\mathcal{Y}}\subset D_N$, with $D_N \setminus U_\mathcal{Y}$ a locally finite union of analytic submanifolds of codimension $\geq 1$, and a non-empty open subcone $\operatorname{Amp}_{\mathcal{Y}}$ of the positive cone in $N\otimes\mathbb{R}$\footnote{The positive cone of $N\otimes\mathbb{R}$ is the set of positive vectors $\{x\in N\otimes\mathbb{R}|x^2>0\}$.}, with the following property:
For every $[\sigma]\in U_{\mathcal{Y}}$ and every $k\in\operatorname{Amp}_{\mathcal{Y}}$, there exists a semi-Fano threefold $Y\in\mathcal{Y}$, a smooth anticanonical K3 divisor $S\subset Y$ with holomorphic two-form $\Omega$, and a marking $h:H^2(S,\mathbb{Z})\rightarrow\Lambda$ such that $[h(\Omega)]=[\sigma]$ and $h^{-1}(k)$ is the image of the restriction to $S$ of a K\"ahler class on $Y$.
\end{proposition}

This motivates the following definition:
\begin{definition}\label{def:N_genericity}
Let $N\subset\Lambda$ be a primitive sublattice, let $\operatorname{Amp}_{\mathcal{Z}}$ be a non-empty open subcone of the positive cone in $N\otimes\mathbb{R}$.
We say that a family of building blocks $\mathcal{Z}$ with polarizing lattice $N$ is \emph{$(N,\operatorname{Amp}_{\mathcal{Z}})$-generic} if there exist a subset $U_{\mathcal{Z}}\subset D_N$ whose complement is a locally finite union of analytic submanifolds of complex codimension $\geq1$, such that, for every $[\sigma]\in U_{\mathcal{Z}}$ and $k\in\operatorname{Amp}_{\mathcal{Z}}$, there exists a building block $(Z,S)\in\mathcal{Z}$, a holomorphic two-form $\Omega$ on $S$, and a marking $h:H^2(S,\mathbb{Z})\rightarrow\Lambda$ for which $[h(\Omega)]=[\sigma]$ and and $h^{-1}(k)$ is the image of the restriction to $S$ of a K\"ahler class on $Z$.
\end{definition}

Thus, $(N,\operatorname{Amp}_{\mathcal{Z}})$-genericity ensures that a generic period in the $N$-polarized period domain $D_N$ can be realized by the K3 fibre of a building block in $\mathcal{Z}$, whilst simultaneously realizing any prescribed class in $\operatorname{Amp}_{\mathcal{Z}}$ as the restriction of a K\"ahler class on the building block.

In \cite{CHNP12,Corti:2012kd} a concrete realization of $(N,\operatorname{Amp}_{\mathcal{Z}})$-generic building blocks is given as follows:
\begin{definition}
For $Y$ in a family $\mathcal{Y}$ of $N$-polarized semi-Fano threefolds with torsion-free $H^3(Y,\mathbb{Z})$, a \emph{building block of semi-Fano type} $(Z,S)$ is obtained by blowing up $Y$ along the smooth curve $C=S_0\cap S_\infty$, where $S_0$ and $S_\infty$ are two general smooth anticanonical divisors in $Y$ intersecting transversely, and taking $S$ to be the proper transform of $S_0$.
\end{definition}

\begin{proposition}
Let $\mathcal{Y}$ be a deformation family of $N$-polarized semi-Fano threefolds, and let $\mathcal{Z}$ be the associated family of building blocks of semi-Fano type. Then $\mathcal{Z}$ is $(N,\operatorname{Amp}_{\mathcal{Z}})$-generic, where $\operatorname{Amp}_{\mathcal{Z}}=\operatorname{Amp}_{\mathcal{Y}}$.
\end{proposition}
\begin{proof}
Let $P_0$ and $P_\infty$ be the sections of $-K_Y$ defining the smooth anticanonical divisors $S_0$ and $S_\infty$ respectively. Then we can give an algebraic realization of $Z$ as a hypersurface in $Y\times\P^1$ defined by 
\begin{equation}\label{eq:corti_building_block}
  Z:\,   \left\{P_0 x_\infty = P_\infty x_0\right\} \subset Y \times \P^1
\end{equation}
where $[x_0:x_\infty]$ are homogeneous coordinates on $\P^1$. The threefolds $Z$ have a projection to $\P^1$ with generic fibre a smooth anticanonical K3 surface in $Y$. In particular, the fibre over $x_0=0$ is isomorphic to the anticanonical divisor
\[
S_0: \, \left\{P_0 = 0\right\} \subset Y \, .
\]
By varying $Y\in\mathcal{Y}$ and the defining polynomials $P_0$ and $P_\infty$, we obtain the family $\mathcal{Z}$ of building blocks.

By Proposition \ref{prop:griffiths_vs_alg}, every period $[\sigma]\in U_{\mathcal{Y}}$ and every class $k\in\operatorname{Amp}_{\mathcal{Y}}$ can be realized simultaneously by a marked smooth anticanonical divisor $S_0\subset Y$ and the restriction of a K\"ahler class on $Y$. Since $|-K_Y|$ is base-point-free, a general choice of $P_\infty$ ensures that $S_\infty$ intersects $S_0$ transversely, allowing $S_0$ to be realized as a fibre of a building block in $\mathcal{Z}$.

Moreover, by \cite[Proposition 3.15]{Corti:2012kd}, the polarizing lattice $N$ is preserved under the blow-up and $\operatorname{Amp}_Y\subseteq\operatorname{Amp}_Z$, where $\operatorname{Amp}_Y$ and $\operatorname{Amp}_Z$ denote the restrictions of the respective K\"ahler cones
to the K3 surface. Hence the required K\"ahler class is also realized as the restriction of a K\"ahler class on $Z$.

Therefore, $\mathcal{Z}$ is $(N,\operatorname{Amp}_{\mathcal{Z}})$-generic with $\operatorname{Amp}_{\mathcal{Z}}=\operatorname{Amp}_{\mathcal{Y}}$.
\end{proof}

We now turn to the orthogonal gluing construction of \cite{Corti:2012kd}, which provides an easy way to find matching pairs of  $(N,\operatorname{Amp}_{\mathcal{Z}})$-generic building blocks.

\begin{definition}\label{def:orthogonal_embeddings}
A pair of primitive embeddings $N_\pm \hookrightarrow \Lambda$, with orthogonal complements $T_\pm$, is called \textit{orthogonal} if
\begin{equation}\label{eq:orthogonal_embeddings}
    N_\pm \otimes \R =  \left[(N_\pm \otimes \R) \cap  (N_\mp \otimes \R)\right] \oplus 
    \left[(N_\pm \otimes \R) \cap  (T_\mp \otimes \R) \right]\, .
\end{equation}
If, in addition, we have $N_+ \cap N_- = \{0\}$, the embeddings are called \textit{perpendicular}. 
\end{definition}
Orthogonality requires each polarizing lattice to decompose, over $\mathbb{R}$, into a common subspace and a subspace orthogonal to the other polarizing lattice.

As an example, let $N_\pm=(2)\oplus(-2)$ and embed the generators $g_\pm$ of $(2)$ into two different $U$ summands of $\Lambda$, and the generators of $(-2)$ into two different roots $\alpha_\pm$ of $-E_8^{\oplus 2}$. 
If $\alpha_\pm$ are linearly independent and $\alpha_+ \cdot \alpha_- \neq 0$, we have that both $(N_+\otimes \R) \cap (N_-\otimes \R) = \{0\}$ and $(N_\pm\otimes \R) \cap (T_\mp\otimes \R) = \R g_\pm$, so these embeddings are not orthogonal. 
If, on the other hand, $\alpha_+ \cdot \alpha_- = 0$, we have that $(N_\pm\otimes \R) \cap (T_\mp\otimes \R) = N_\pm \otimes \R$ and so these embeddings are perpendicular. 

It is convenient to define the lattices
\begin{equation}\label{eq:lattice_definitions}
\begin{aligned}
        R & := N_+ \cap N_- \\
        W_\pm & : = N_\pm \cap T_\mp \\
        W & := N_+ + N_- \\
        T & := T_+ \cap T_- = W^\perp \\
        \Gamma_\pm & := (T \oplus W_\mp)^\perp 
\end{aligned}
\end{equation}
These obey
\[
    |W| = |N_+| + |N_-| - |R|
\]
and hence
\[
|T| = 22- |N_+| - |N_-| + |R| \, .
\]
For orthogonal embeddings, we also have that
\[
 |N_\pm| = |R| + |W_\pm|  \, .
\]

When the common lattice $R$ is negative definite, $W_\pm$ each have one positive direction. The orthogonal complement $T$ also has one positive direction, provided $W$ with signature $(2,|W|-2)$ is embedded in the K3 lattice $\Lambda$. These three positive directions provide the geometric data needed for the hyper-K\"ahler rotation.

\begin{proposition}[Proposition 6.18 of \cite{Corti:2012kd}]\label{prop:orthogonal_matching}
Let $N_\pm\subset\Lambda$ be primitive sublattices of signature $(1,|N|-1)$, let $\operatorname{Amp}_{\mathcal{Z}_\pm}$ be non-empty open subcones in the positive cones of $N_\pm\otimes\mathbb{R}$ and let $\mathcal{Z}_\pm$ be $(N_\pm,\operatorname{Amp}_{\mathcal{Z}_\pm})$-generic families of building blocks.
Furthermore, suppose that
\begin{enumerate}
    \item $R=N_+\cap N_-$ is negative definite,
    \item the embeddings $N_\pm\hookrightarrow\Lambda$ are orthogonal, and
    \item $\operatorname{Amp}{\mathcal{Z}_\pm}$ has a non-empty intersection with $W_\pm$.
\end{enumerate}
Then there exist building blocks $(Z_\pm,S_\pm)\in\mathcal{Z}_\pm$ and markings $h_\pm:H^{2}(S_\pm,\mathbb{Z})\rightarrow\Lambda$ such that the K\"ahler forms $\omega_\pm$ and holomorphic two-forms $\Omega_\pm$ on $S_\pm$ satisfy
\begin{equation}
\begin{aligned}
    h_+(\omega_+)&=h_-(\operatorname{Re}\Omega_-),\\
    h_-(\omega_-)&=h_+(\operatorname{Re}\Omega_+),\\
    h_+(\operatorname{Im}\Omega_+)&=-h_-(\operatorname{Im}\Omega_-),
\end{aligned}
\end{equation}
\end{proposition}

\begin{proof}
We briefly outline the proof.

Writing $\mathbb{P}(V^+)$ for the projectivization of the positive cone in $V$, consider the parameter space 
\[
    D:= \mathbb{P}((W_+\otimes\mathbb{R})^+) \times \mathbb{P}((W_-\otimes\mathbb{R})^+) \times \mathbb{P}((T\otimes\mathbb{R})^+).
\]
There are natural projections
\[
    p_\pm:D\rightarrow D_{N_\pm},
\]
defined by
\begin{align*}
    p_+(\ell_+,\ell_-,\ell_0) &= \langle\ell_-,\ell_0\rangle,\\
    p_-(\ell_+,\ell_-,\ell_0) &= \langle\ell_+,-\ell_0\rangle,
\end{align*}

The images of these projections are real submanifolds of $D_{N_\pm}$. Orthogonality ensures that they have maximal possible real dimension
\begin{align*}
\dim_{\mathbb{C}}D_{N_\pm} &= 20-n_\pm \\
\dim_{\mathbb{R}}p_\pm(D)&=(n_\mp-r-1)+(22-n_+-n_-+r-1) =20-n_\pm.
\end{align*}
where $n_\pm=|N_\pm|$ and $r=|R|$.

This means that no proper complex analytic subset of $D_{N_\pm}$ can contain an open subset of $p_\pm(D)$. Consequently, the inverse images under $p_\pm$ of the exceptional loci $D_{N_\pm}\setminus U_{\mathcal{Z}_\pm}$ have positive real codimension in $D$.

By the third assumption, the subset 
\[
    \mathcal{A}:= \left\{ (\ell_+,\ell_-,\ell_0)\in D \middle| \ell_\pm\subset\operatorname{Amp}_{\mathcal{Z}_\pm} \right\}
\]
is non-empty and open. Removing the inverse images of the exceptional loci therefore leaves a non-empty set
\[ 
    \mathcal{A} \cap p_+^{-1}(U_{\mathcal{Z}_+}) \cap p_-^{-1}(U_{\mathcal{Z}_-}) \neq\emptyset.
\]
Choosing a point in this intersection provides matching period and K\"ahler data that can be realized by building blocks in the two deformation families. 
\end{proof}

The remaining problem is therefore to construct suitable primitive orthogonal embeddings of the polarizing lattices into $\Lambda$.
In the special case of perpendicular gluing, where $R=\{0\}$, the K\"ahler cone condition in Proposition \ref{prop:orthogonal_matching} is automatically satisfied, since $W_\pm=N_\pm$ and the cones $\operatorname{Amp}_{\mathcal{Z}\pm}$ are non-empty. Moreover, a sufficient condition for the existence of a primitive embedding $W\hookrightarrow\Lambda$, when $R = \{0\}$, following from Nikulin's embedding theorem \cite{Nikulin_1980}, is
\begin{equation}\label{eq:perp_gluing}
    |N_+|+|N_-|\leq 11.
\end{equation}

One can construct suitable families $\mathcal{Z}$ of $(N,\operatorname{Amp}_\mathcal{Z})$-generic building blocks from deformation families of $N$ lattice polarized semi-Fano threefolds. In this case, we can use Proposition \ref{prop:orthogonal_matching} to find examples of perpendicular matching pairs by simply checking that \eqref{eq:perp_gluing} is satisfied.

\subsection{Orthogonal matching with building blocks from projecting tops}
\label{sec:tops_orthogonal_matching}

Following in the footsteps of \cite{Corti:2012kd}, we wish to perform orthogonal gluing using our dataset of building blocks. To do so, we must first prove $(N_\pm,\text{Amp}_{\mathcal{Z}_\pm})$-generictiy for the families $\mathcal{Z}_{(\Diamond,\Diamond^\circ)}$ of building blocks in our dataset $\mathcal{D}$. Since the K3 fibres of a building block in $\mathcal{D}$ belong to the family of anticanonical hypersurfaces of a toric semi-Fano threefold, we can use Proposition \ref{prop:griffiths_vs_alg} to prove $(N_\pm,\text{Amp}_{\mathcal{Z}_\pm})$-generictiy after imposing additional constraints. 

Let us first discuss how to reproduce building blocks of semi-Fano type using projecting tops. 
\begin{definition}
For a given fibre polytope $\Delta_F^\circ$ with vertices $\nu_i$, the top $\Diamond^\circ_0$ which is given by 
\begin{equation}
    \Diamond^\circ_0 = \langle (\nu_1,0),(\nu_2,0),\cdots,(0,0,0,1) \rangle_{conv}
\end{equation}
is called the \emph{trivial top} over  $\Delta_F^\circ$. 
\end{definition}

\begin{proposition}
Let $Y$ be a toric semi-Fano threefold defined by the reflexive polytope $\Delta_F^\circ$ and let $\Diamond^\circ_0$ be the trivial top over $\Delta_F^\circ$. Then the generic hypersurface $Z_{(\Diamond_0,\Diamond^\circ_0)}$ defined by \eqref{eq:tophypersurface}, with the corresponding toric refinement, is a building block of semi-Fano type.
\end{proposition}
\begin{proof}
By Definition \ref{def:dualtops}, the dual of the trivial top $\Diamond_0$ is given by 
\[
    \Diamond_0 = \langle (\mu_1,0),  (\mu_2,0),\cdots, (\mu_1,-1),  (\mu_2,-1),\cdots  \rangle_{conv}
\]
where $\mu_k$ are the three-dimensional vertices of $\Delta_F$. 

It follows that the normal fan of $\Diamond_0$ is the product
\[
    \Sigma_n(\Diamond_0) = \Sigma_n(\Delta_F)\times\Sigma_{\P^1}
\]
Denoting by $\Sigma_Y$ the refined fan defining $Y$, we have 
\[
    \Sigma = \Sigma_Y\times\Sigma_{\P^1}
\]
so that the ambient toric variety is $\P_{\Sigma}=Y\times\P^1$.

By inspecting \eqref{eq:tophypersurface}, we see that the defining equation of $Z_{(\Diamond_0,\Diamond^\circ_0)}$ takes the form
\[
    x_\infty
    \sum_{\mu\in\Delta_F\cap M_F}
    c_{(\mu,0)}
    \prod_i z_i^{\langle\mu,\nu_i\rangle+1}
    +
    x_0
    \sum_{\mu\in\Delta_F\cap M_F}
    c_{(\mu,-1)}
    \prod_i z_i^{\langle\mu,\nu_i\rangle+1}
    =0,
\]
where $x_0=z_0$ is the homogeneous coordinate associated with the ray through $\nu_e=(0,0,0,-1)$, and $x_\infty$ is the coordinate
associated with the ray through $(0,0,0,1)$.

The two sums define independent sections of $Y$. Thus the hypersurface equation can be written as
\[
    Z_{(\Diamond_0,\Diamond^\circ_0)}:\{P_0x_\infty=P_\infty x_0\} \subset Y\times\P^1,
\]
which coincides with \eqref{eq:corti_building_block}.

Since $Y$ is a smooth projective toric threefold $H^3(Y,\mathbb{Z})=0$. Moreover, since $-K_Y$ is nef, it is globally generated and therefore general choices of $P_0$ and $P_\infty$ define smooth anticanonical divisors intersecting transversally. We conclude that  $Z_{(\Diamond_0,\Diamond^\circ_0)}$ is a building block of semi-Fano type.
\end{proof}

We may define a family $\mathcal{Z}_{(\Diamond_0,\Diamond_0^\circ)}$ of building blocks by both varying the defining hypersurface polynomial of $Z_{(\Diamond_0,\Diamond_0^\circ)}$ in $Y\times\P^1$, as well as varying $Y$ in the lattice polarized family $\mathcal{Y}$. 
Since this is a family of building blocks of semi-Fano type, it follows from Proposition \ref{prop:griffiths_vs_alg} that $\mathcal{Z}_{(\Diamond_0,\Diamond_0^\circ)}$ is $(N,\operatorname{Amp}_{\mathcal{Z}})$-generic where $\operatorname{Amp}_{\mathcal{Z}}=\operatorname{Amp}_{\mathcal{Y}}$.
We can generalize this to include all tops where $N=\text{Pic}(Y)$. The key observation is that we can still use Proposition \ref{prop:griffiths_vs_alg} for the asymptotic K3 surface in this case. 

\begin{proposition}\label{prop:top_block_genericity}
Let $(\Diamond,\Diamond^\circ)$ be a dual pair of projecting tops with fibre polytopes $(\Delta_F,\Delta_F^\circ)$, and let $Y$ be the smooth toric threefold corresponding to the refined normal fan of $\Delta_F$ with rays for every lattice point in $\Delta_F^\circ$.
Let $\mathcal Z_{(\lozenge,\lozenge^\circ)}$ denote the family of building blocks obtained from the projecting top construction defined by \eqref{eq:tophypersurface}, allowing the coefficients of the defining top hypersurface to vary, and $Y$ to vary within the lattice polarized family $\mathcal{Y}$. 
If
\begin{enumerate}
    \item $Y$ is semi-Fano, i.e. $\Delta_F^\circ$ contains no interior points to facets, and
    \item $N_{(\Diamond,\Diamond^\circ)}=\text{Pic}(Y)$,
\end{enumerate}
then $\mathcal{Z}_{(\lozenge,\lozenge^\circ)}$ is $(N,\text{Amp}_\mathcal{Z})$-generic.    
\end{proposition}

\begin{proof}
In the following, we assume that the fibre polytope $\Delta^\circ_F$ is fixed for all tops we consider. The key idea to show this result is to start from the trivial top $\Diamond^\circ_0$ corresponding to \eqref{eq:corti_building_block}, for which we have the desired genericity, i.e., we can find a member of the family such that the asymptotic K3 fibre defined by $z_0=0$ can be made to satisfy gluing conditions. 
Here, the defining equation of $Z$ has the form
\begin{equation}\label{eq:proofdefeqvanillatop}
    P_0 z_\infty = P_\infty z_0
\end{equation}
where the asymptotic K3 fibre, which sits over $z_0=0$, is given by $P_0 = 0$ inside of $Y$. Note that $z_0$ is associated to the ray through $\nu_e = (0,0,0,-1)$.

Let us now consider the case of a top $\Diamond^\circ \supset \Diamond^\circ_0$ which contains the trivial top $\Diamond^\circ_0$. This implies that $\Diamond \subset \Diamond_0$, and we can restrict \eqref{eq:proofdefeqvanillatop} to only contain those monomials in 
\eqref{eq:tophypersurface} which are associated to lattice points on 
$\Diamond$. As $\Diamond \subset \Diamond_0$, this means that \eqref{eq:proofdefeqvanillatop} will contain fewer terms and some monomials will be absent. As we are keeping $\Delta_F$ fixed here, the monomials in question are all associated with lattice points of the form $(m,h)$ with $m \in \Delta_F$ and $h<0$. It now follows from \eqref{eq:tophypersurface} that this only affects the terms in $P_\infty z_0$. But this implies that the asymptotic K3 fibre $S_0$ defined by $z_0 = P_0 = 0$ is unchanged as an algebraic hypersurface in $Y$, so that it has the same genericity properties. 

However, the threefold we have just constructed may be singular. We can find $Z_{(\Diamond,\Diamond^\circ)}$ by refining the fan of the ambient toric variety to include rays through all lattice points on  $\Diamond^\circ$. This is a crepant resolution which will result in a smooth building block $Z_{(\Diamond,\Diamond^\circ)}$ by \cite{Braun:2016igl}. 

Such a fan refinement can be equivalently described as a sequence of weighted blowups\footnote{See \cite{Reid1987Young} for a classic exposition of weighted blowups and \cite{Braun:2014kla,Braun:2015hkv} for a pedagogical discussion in the context of toric hypersurfaces.} along intersections among divisors from $N_{(\lozenge,\lozenge^\circ)}$ together with $D_\infty$, the divisor associated with $z_\infty$. 
Such blowups exist for any member $Y$ of the family $\mathcal{Y}$: as $\mathcal{Y}$ is polarized by $N_{(\lozenge,\lozenge^\circ)}$, it retains all the divisors needed to describe the necessary blowups. This means that while we may no longer be able to describe the resulting space as a hypersurface in a toric variety, but only as a deformation thereof, we can still use the toric description to work out the needed topological data of the building block. 

Furthermore, none of the exceptional divisors can meet $D_0$, i.e., the asymptotic K3 hypersurface $S_0$ remains unchanged. In particular, we may set all of the homogeneous coordinates associated with the exceptional divisors of the blowups to one when describing the algebraic hypersurface $S_0$. As we can perform the blowups introducing rays through points in $\Diamond^\circ \setminus \Diamond^\circ_0$ for any point in the K\"ahler cone of $Z_{(\Diamond_0,\Diamond^\circ_0)}$, its restriction to $S_0$ will also be unaffected. 

If a matching existed for $S_0$ in $Z_{(\Diamond_0,\Diamond^\circ_0)}$, the same matching persists for $Z_{(\Diamond,\Diamond^\circ)}$ if $N_{(\Diamond,\Diamond^\circ)} = N_{(\Diamond_0,\Diamond^\circ_0)} = \operatorname{Pic}(Y)$. The last condition is crucial to enable the use of Proposition \ref{prop:griffiths_vs_alg}. 

As not all tops contain $\Diamond^\circ_0$, we also need to consider other $F$-minimal tops. Keeping $\Delta^\circ_F$ fixed, let us consider the $F$-minimal top $\Diamond^\circ_\nu$  and let us assume that $N_{(\lozenge_\nu,\lozenge^\circ_\nu)} = \operatorname{Pic}(Y)$. Although the defining equation of the associated building block is not of the form \eqref{eq:proofdefeqvanillatop}, because the ambient variety of our building block is now a fibration of $Y$ over $\P^1$, we again take $z_0=0$ to define the asymptotic K3 fibre $S_0$. This K3 surface will again be a generic hypersurface in $Y$:  the defining monomials originate purely from $\Delta_F$, and are unchanged from the case of a trivial top. Since the fibration of $Y$ is simply defined by making some divisor in $N_{(\lozenge_\nu,\lozenge^\circ_\nu)}$ a section of a line bundle over the base $\P^1$, we can still deform $Y$ in the $N_{(\lozenge_\nu,\lozenge^\circ_\nu)}$-lattice polarized family $\mathcal{Y}$. Finally, note that while the K\"ahler cone of the building block is no longer the product of the K\"ahler cone of $Y$ and the base $\P^1$, it is still open in $N$ and non-empty, which is all we need to use Proposition \ref{prop:griffiths_vs_alg}. We can now use the same logic as above to show that we have genericity for any top $\Diamond^\circ$ containing 
 $\Diamond^\circ_\nu$ as long as $N_{(\Diamond,\Diamond^\circ)} = \operatorname{Pic}(Y)$.
\end{proof}

While the above proposition only mildly generalizes the matching argument
for building blocks of semi-Fano type considered in \cite{Corti:2012kd}, it gives us access to a large class of building blocks with appropriate genericity properties. In fact, building blocks of this type are already considered in \cite{Corti:2012kd} (see e.g., Example 7.8. in \cite{Halverson:2014tya}). Here, the strength of the toric description is that it gives us access to non-generic pencils for which we can still have a generic asymptotic K3 fibre and building block by automatizing the (otherwise cumbersome) resolution of singularities. \\

Let us conclude this section by formulating and motivating a conjecture regarding general tops. 
\begin{conjecture}\label{conj:top_block_genericity}
Let $\Delta^\circ_F$ be a reflexive polytope without interior points to facets, so that an appropriately refined normal fan of $\Delta_F$ gives rise to a smooth toric semi-Fano threefold $Y$. For any top $\Diamond^\circ$ with fibre polytope $\Delta^\circ_F$ there is a family of threefolds $\mathcal{Z}_{(\Diamond,\Diamond^\circ)}$ (which contains $Z_{(\Diamond,\Diamond^\circ)}$) with polarizing lattice $N=N_{(\lozenge,\lozenge^\circ)}$, asymptotic K3 fibre $S$ and marking $h$ such that 
\begin{enumerate}
    \item There is an open cone $\mathcal{K}$ contained in the positive cone in $N\otimes \R$, such that for every element $k$ of $\mathcal{K}$ there exists a smooth threefold in $\mathcal{Z}_{(\Diamond,\Diamond^\circ)}$ for which $h(k)$ is the K\"ahler class of $S$. 
    \item There exists a subset $\mathcal{U}_Z \subset D_{N}$ of the Griffiths domain of $N$-polarized K3 surfaces whose complement is a locally finite union of analytic submanifolds, such that there exists a smooth threefold in $\mathcal{Z}_{(\Diamond,\Diamond^\circ)}$ for which
    $[h(\Omega)] = [\sigma]$ for all $\sigma \in \mathcal{U}_Z$.     
    \end{enumerate}
\end{conjecture}
With this conjecture we can repeat the analysis word for word leading to Proposition \ref{prop:orthogonal_matching} and find matching pairs among the set of all building blocks classified in this work. 

Let us make some remarks concerning this conjecture:
The crucial difference from what we considered before is that $N$ is no longer equal to $\operatorname{Pic}(Y)$. We can hence no longer realize an open subcone of
$N \otimes \R$ using different K\"ahler classes on $Y$. However, the contribution of $|N|$ to $h^{1,1}(Z_{(\Diamond,\Diamond^\circ)})$ suggests that we can perform K\"ahler deformations on $Z_{(\Diamond,\Diamond^\circ)}$ as an abstract threefold (after which it is no longer realized as a toric hypersurface) which gives us such an open cone. 

Given that the asymptotic K3 surface $S$ is still realized as a generic algebraic hypersurface in $Y$, we have the analogue of the second assertion of our conjecture for the Griffiths domain $D_{\operatorname{Pic}(Y)}$ by Proposition \ref{prop:griffiths_vs_alg}. As $D_{\operatorname{Pic}(Y)}$ is of higher dimension that $D_N$, Proposition \ref{prop:griffiths_vs_alg} does not give us a corresponding statement for $D_N$ since this subvariety of the Griffiths domain could be entirely missed by $U_\mathcal{Z}$. However, this is not possible because the algebraic family of toric hypersurfaces constructed as $Z_{(\Diamond,\Diamond^\circ)}$ in \eqref{eq:tophypersurface} realizes at least some subset of $D_N$. Furthermore, we already know deformations of $Y$ in a family $\mathcal{Y}$ allows us to realize $D_{\operatorname{Pic}(Y)}$ up to submanifolds of codimension $\geq 1$, and the restriction of $D_{\operatorname{Pic}(Y)}$ to $D_N$ should be understood as only utilizing some of the complex structure deformations of $Y$.

\subsection{Skew matching}
\label{sec:skew_matching}

Orthogonal matching is substantially easier than the general matching problem, however it is severely constrained, and many potential matchings are excluded a priori. 

The authors of \cite{CHNP12} do present a small number of \textit{hand-crafted non-orthogonal gluings}, where the polarizing lattices intersect non-trivially. The problem of finding matchings with skew (i.e. non-orthogonal) configurations was further studied by Crowley and Nordstr\"om in \cite{2014arXiv1411.0656C}, where the  deformation-theoretic conditions required for such matchings were explicitly described. The authors also provide a few more hand crafted examples of skew matching pairs. 
The examples in \cite{CHNP12} and \cite{2014arXiv1411.0656C} demonstrate that skew matchings exist, but the approach remains ad hoc and does not lead to a systematic classification of all possible matchings. This motivates the search for more flexible gluing techniques thereby enlarging the landscape. 

For a matching with the prescribed configuration to exist, there must exist mutually orthogonal positive classes 
\[
    k_\pm\in W_\pm\otimes\mathbb{R}, \qquad  k_0\in T\otimes\mathbb{R},
\]
such that $k_\pm$ are the images, under the markings $h_\pm$, of the restrictions of K\"ahler classes on $Z_\pm$, and
\[
    \langle k_\mp,\pm k_0\rangle
\]
are the corresponding period points of the marked K3 surfaces $S_\pm$.

In particular, since $\Gamma_\pm$ as defined in~\eqref{eq:lattice_definitions}, is orthogonal to $\langle k_\mp,\pm k_0\rangle$, we must have
\[
    N_\pm\subseteq\Gamma_\pm
    \subseteq h_\pm(\operatorname{Pic}(S_\pm)).
    \label{eq:skew_picard_inclusion}
\]
Thus, the configuration of embeddings determines not only the relative positions of the polarizing lattices but also additional algebraic classes which must be present in the Picard lattices of the K3 fibres.
In the case of an orthogonal configuration, the real vector space $W\otimes\mathbb{R}$ admits the orthogonal decomposition
\begin{equation}
    W\otimes\mathbb{R} =
    (W_+\otimes\mathbb{R})\oplus
    (W_-\otimes\mathbb{R})\oplus
    ((N_+\cap N_-)\otimes\mathbb{R}),
\end{equation}
from which it follows that $\Gamma_\pm=N_\pm$. For a skew-configuration, however, we have the strict inclusions $N_\pm\subsetneq\Gamma_\pm$. Skew matching therefore requires K3 fibres whose periods lie in the proper subdomains $D_{\Gamma_\pm}\subsetneq D_{N_\pm}$, of complex codimension $|\Gamma_\pm|-|N_\pm|$. 
The $(N,\operatorname{Amp}_{\mathcal{Z}_\pm})$-genericity does not guarantee the realization of periods in these subdomains. This motivates the following generalization of Definition \ref{def:N_genericity}:

\begin{definition}\label{def:Gamma_genericity}
Let $\mathcal{Z}$ be a family of $N$ polarized building blocks, and let $N\subseteq\Gamma\subset\Lambda$ be a primitive non-degenerate sublattice.
We say that $\mathcal{Z}$ is \emph{$(\Gamma,\operatorname{Amp}_{\mathcal{Z}})$-generic}
if the conditions of Definition \ref{def:N_genericity} hold with the period domain $D_N$ replaced by $D_\Gamma$, while the cone $\operatorname{Amp}_{\mathcal{Z}}$ remains a non-empty open subcone of $(N\otimes\mathbb{R})^+$.
\end{definition}

The significance of these enlarged polarizing lattices is made precise by the following matching result from \cite{2014arXiv1411.0656C}, which we state in the setting of building blocks:
\begin{proposition}[{\cite[Proposition 5.8]{2014arXiv1411.0656C}}]
\label{prop:skew_matching}
Let $N_\pm\hookrightarrow\Lambda$ be a configuration of primitive embeddings of non degenerate lattices, and let $\mathcal{Z}_\pm$ be families of $N_\pm$-polarized building blocks. Define the lattices $W$, $T$, $W_\pm$ and $\Gamma_\pm$ as in \eqref{eq:lattice_definitions}.
Suppose there exist non-empty open cones $\operatorname{Amp}_{\mathcal{Z}_\pm}\subseteq (N_\pm\otimes\mathbb{R})^+$ such that
\begin{enumerate}
    \item the families $\mathcal{Z}_\pm$ are
    $(\Gamma_\pm,\operatorname{Amp}_{\mathcal{Z}_\pm})$-generic, and 
    \item
    $\operatorname{Amp}_{\mathcal{Z}_\pm}$ has a non-empty intersection with $W_\pm$.
\end{enumerate}

Then there exists an open dense subcone
\begin{equation}
    \mathcal{W}\subseteq
    \left((W_+\otimes\mathbb{R})\cap\operatorname{Amp}_{\mathcal{Z}_+}\right)
    \times
    \left((W_-\otimes\mathbb{R})\cap\operatorname{Amp}_{\mathcal{Z}_-}\right)
\end{equation}
such that, for every $(k_+,k_-)\in\mathcal{W}$ with $k_+^2=k_-^2$, there are building blocks $(Z_\pm,S_\pm)\in\mathcal{Z}_\pm$ admitting a matching with the prescribed configuration of embeddings $N_\pm\hookrightarrow\Lambda$.
\end{proposition}

In this work we do not establish $(\Gamma_\pm,\operatorname{Amp}_{\mathcal{Z}_\pm})$-genericity for families of building blocks constructed from projecting tops; this requires a more detailed understanding of the K3 fibres than can be presently realized.
Nevertheless, we make progress towards identifying candidate skew matchings by considering a number of necessary conditions on the configuration of the polarizing lattices.

\begin{proposition}
\label{prop:necessary_skew_conditions}
Let $N_\pm\hookrightarrow\Lambda$ be a configuration of primitive embeddings of polarizing lattices associated with a pair of building blocks $(Z_\pm,S_\pm)$. Define the lattices $R,W_\pm,W,T,\Gamma_\pm$ as in \eqref{eq:lattice_definitions} and 
\begin{equation}
    \Gamma = \Gamma_+ \cap \Gamma_-.
\end{equation}
Let $C$ denote the mixed intersection matrix
\begin{equation}
    C_{ab}=e_a^+\cdot e_b^-,
\end{equation}
where $\{e_a^+\}$ and $\{e_b^-\}$ are integral bases for $N_+$ and $N_-$, respectively, and let $c=\operatorname{rk}C$.

If there exists a matching with the prescribed configuration, then the following conditions must hold:
\begin{enumerate}
    \item The lattices $W$, $W_\pm$ and $T$ are non-degenerate and have signatures
    \begin{equation}
        \begin{aligned}
            \operatorname{sign}(W) &= (2,w-2),\\
            \operatorname{sign}(W_\pm) &= (1,w_\pm-1)\\
            \operatorname{sign}(T) &= (1,21-w)
        \end{aligned}
    \end{equation}
    where $w_\pm=|W_\pm|$ and $w=|W|$.
    \item The lattice $R$ is negative definite and 
    \begin{equation}
        r \leq c \leq \min{(n_+,n_-)}-1
    \end{equation}
    where $n_\pm=|N_\pm|$ and $r=|R|$.
    \item The lattices $\Gamma_\pm$ have signatures
    \begin{equation}
        \operatorname{sign}(\Gamma_\pm) = (1,n_\pm+c-r-1)
    \end{equation}
    \item The lattice $\Gamma$ is negative definite, has rank 
    \begin{equation}
        |\Gamma| = 2c - r,
    \end{equation}
    and contains no $(-2)$-classes, i.e. 
    \begin{equation}
        \{\delta\in\Gamma:\delta^2=-2\} = \emptyset
    \end{equation}
\end{enumerate}
\end{proposition}

\begin{proof}
Suppose that a matching with the prescribed configuration exists. Then there are mutually orthogonal positive classes $k_\pm\in W_\pm\otimes\mathbb{R}$ and $k_0\in T\otimes\mathbb{R}$.
Let
\begin{equation}
    P=\langle k_+,k_-,k_0\rangle.
\end{equation}
Since $\Lambda$ has signature $(3,19)$, the subspace $P$ is positive definite and its orthogonal complement $P^\perp$ is negative definite.

Since $W_\pm\otimes\mathbb{R}$ contains the positive class $k_\pm$ and is contained in $N_\pm\otimes\mathbb{R}$, its orthogonal complement to $k_\pm$ within $W_\pm\otimes\mathbb{R}$ is negative definite. Hence $W_\pm$ has signature $(1,w_\pm-1)$.

Similarly, $W\otimes\mathbb{R}$ contains the positive-definite two-plane $\langle k_+,k_-\rangle$ and is orthogonal to $k_0$. Its orthogonal complement to $\langle k_+,k_-\rangle$ within $W\otimes\mathbb{R}$ is therefore contained in $P^\perp$ and
is negative definite. Consequently, $W$ is non-degenerate and has signature $(2,w-2)$. Since $T=W^\perp$, it also follows that $T$ has signature
$(1,21-w)$. We have successfully obtained the first set of conditions.

Now, every element of $R$ is orthogonal to each of the classes $k_+,k_-$ and $k_0$, so that $R\otimes\mathbb{R}\subset P^\perp$. Thus $R$ is negative definite. The pairing induced on $R$ by the mixed intersection form is non-degenerate, which implies that $c\geq r$.

The lattices $W_\pm$ are the kernels of the homomorphisms induced by the mixed pairing,
\begin{equation}
    N_\pm\rightarrow N_\mp^*
\end{equation}
Since these homomorphisms have the same rank $c$, we have
\begin{equation}
    w_\pm=n_\pm-c.
    \label{eq:skew_W_ranks}
\end{equation}
As each of the lattices $W_\pm$ contains a positive class, $w_\pm\geq1$, and hence $c\leq\min(n_+,n_-)-1$.

The subspaces $W_\pm\otimes\mathbb{R}$ and $R\otimes\mathbb{R}$ are mutually orthogonal and non-degenerate. The dimension of their direct sum is 
\begin{equation}
    w_++w_-+r = n_++n_--2c+r
\end{equation}
Since $w=n_++n_--r$, this direct sum exhausts $W\otimes\mathbb{R}$ if and only if $c=r$. This is precisely the condition that the configuration is orthogonal. For a skew configuration $c>r$. 

Denoting the primitive closure of $W$ in $\Lambda$ by $\overline{W}=(W\otimes\mathbb{Q})\cap\Lambda$, we can express the lattices $\Gamma_\pm$ as
\begin{equation}
    \Gamma_\pm=\overline{W}\cap W_\mp^\perp.
\end{equation}
Next, since $\Gamma_\pm$ is the orthogonal complement of $W_\pm$ in $\overline{W}$ and since $W_\pm$ is non-degenerate with signature $(1,w_\pm-1)$, we obtain 
\begin{equation}
\begin{aligned}
    \operatorname{sign}(\Gamma_\pm) &= (1,w-w_\mp-1) \\
    &= (1,(n_++n_--r)-(n_\pm-c)-1) \\
    &= (1,n_\mp+c-r-1)
\end{aligned}
\end{equation}

Finally, by construction 
\begin{equation}
    \Gamma = \overline{W}\cap(W_++W_-)^\perp.
\end{equation}
Since $W_+\otimes\mathbb{R}$ and $W_-\otimes\mathbb{R}$ are orthogonal non-degenerate subspaces of $W\otimes\mathbb{R}$, each with one positive direction, their orthogonal complement in $W\otimes\mathbb{R}$ is negative definite. Thus, $\Gamma$ is
negative definite and
\begin{equation}
\begin{aligned}
    |\Gamma| &= w - w_+ - w_- \\
    &= (n_++n_--r)-(n_+-c)-(n_--c)\\
    &= 2c-r.
\end{aligned}
\end{equation}

Suppose there exists a class $\delta\in\Gamma$ with $\delta^2=-2$. Since
\begin{equation}
    \Gamma\subseteq\Gamma_\pm\subseteq h_\pm(\operatorname{Pic}(S_\pm)),
\end{equation}
the inverse images $h_\pm^{-1}(\delta)$ are integral $(1,1)$-classes on the K3 surfaces $S_\pm$. By the Riemann--Roch theorem for K3 surfaces, either $h_\pm^{-1}(\delta)$ or $-h_\pm^{-1}(\delta)$ is the class of a non-zero effective divisor. Since a K\"ahler class pairs
strictly positively with every non-zero effective divisor, we must have $k_\pm\cdot\delta\neq0$. However, by definition, every element of $\Gamma$ is orthogonal to $W_\pm$, and hence to $k_\pm$. This is a contradiction, so $\Gamma$ cannot contain any
$(-2)$-classes.
\end{proof}

All of these conditions can be checked explicitly given a pair of primitive embeddings $N_\pm\hookrightarrow\Lambda$. Together with the computation of the restricted K\"ahler cones of building blocks constructed from projecting tops, these
conditions provide a framework for computationally searching for candidate skew matchings in our dataset.

We emphasize, however, that these conditions are necessary but not sufficient for the existence of a skew matching. Whilst a configuration satisfying these conditions is
compatible with the lattice-theoretic requirements of a hyper-K\"ahler rotation, it remains to establish that the corresponding $\Gamma_\pm$-polarized K3 surfaces can be
realized as fibres of building blocks in the respective families, together with the required K\"ahler classes. Establishing the $(\Gamma_\pm,\operatorname{Amp}_{\mathcal{Z}_\pm})$-genericity required to completely determine skew-matching is left to future work.

\section{Dataset of $G_2$ manifolds from pairs of matching building blocks}
\label{sec:data}

Having outlined the matching problem, we can now look for matching pairs in our dataset of 207,765 top building blocks (see Section \ref{sec:top-class}). As we have learned, the existence of a matching depends on the genericity of the family of building blocks $\mathcal{Z_\pm}$, and the configuration of the primitive embeddings\footnote{These embeddings are induced by the markings $h:H^2(S_\pm,\mathbb{Z})\rightarrow\Lambda$ of the K3 surfaces $S_\pm$.} $N_\pm\hookrightarrow\Lambda$. 
However, such embeddings are not unique. Given a primitive embedding $\iota:N\hookrightarrow\Lambda$, any isometry $g\in O(\Lambda)$ determines another primitive embedding $g\circ\iota$. A complete classification of matchings between two building blocks would therefore require considering all configurations of embeddings. Since an exhaustive search is not feasible, we restrict our analysis to a single choice of primitive embedding for each building block in our dataset.  This means that our search is not exhaustive and may overlook matchings that arise from alternative configurations of embeddings. 

For background on the lattice theory underlying primitive embeddings and details of their computation for the polarizing lattices of building blocks in our dataset, see Appendix \ref{sec:primitive_embeddings}. 
We record the primitive embeddings $N\hookrightarrow\Lambda$ by a basis matrix $B_N$, whose rows express the basis vectors of $N$ in a fixed basis of $\Lambda$. Similarly, we record a basis matrix $B_T$ for the orthogonal complement lattice $T=N^\perp\subset\Lambda$. The resulting data may be viewed as an enhancement of the original dataset
\[
\mathcal{D}' = \{ \Diamond^{\circ}_{i},\Diamond_{i},\Delta_{F_{i}}^{\circ},\Delta_{F_{i}}, I_{N_{i}}, |K_{i}|,h^{1,1}_{i},h^{1,2}_{i},B_{N_{i}},B_{T_{i}} \}_{i\in1,...,207765}.
\]

\subsection{Orthogonal and perpendicular matching pairs}

In this section, we will construct TCS $G_2$ manifolds from the building block families $\mathcal{Z}$ in our dataset $\mathcal{D}'$ by finding pairs that satisfy the orthogonal gluing conditions in Proposition \ref{prop:orthogonal_matching}. For these cases, there exist building blocks $(Z_\pm,S_\pm)$ in the families $\mathcal{Z}_\pm$ with a hyper-K\"ahler rotation $\mathfrak{r}:S_+\rightarrow S_-$ between the K3 surfaces, such that $(Z_\pm,S_\pm)$ can be glued together using \eqref{eq:glue_diffeo} to create a compact $G_2$ manifold.

To start, we reduce our dataset of $207,765$ projecting tops to those cases where $N=\text{Pic}_{tor}$, where we know the $(N,\text{Amp}_\mathcal{Z})$-genericity condition \ref{def:N_genericity} holds for the associated building block families (see Proposition \ref{prop:top_block_genericity}). There are $119,705$ such tops. 
From this list, we then determine which pairs satisfy the perpendicular embedding condition on the ranks of the polarizing lattices \eqref{eq:perp_gluing}. Of the $7.2\times10^{9}$ possible pairs, we find that $5.1\times10^8$ satisfy this property.  

For such pairs, there exist primitive embeddings $N_\pm\hookrightarrow\Lambda$ of the polarizing lattices that are perpendicular in the sense of Definition \ref{def:orthogonal_embeddings}, and therefore by Proposition \ref{prop:orthogonal_matching} the pair can be matched. In this case, $N_+\cap N_-=\{0\}$ and $N_\pm \cap T_\mp = N_\pm$ and the formulae for the Betti numbers of the resulting $G_2$ seven-manifolds reduce to:
\begin{equation}\label{eq:betti_perp}
\begin{split}
    b_{2}(M) &=  |K_{+}| + |K_{-}| \\
    b_{3}(M) &= 23  + 2h^{1,2}(Z_{+}) + 2h^{1,2}(Z_{-}) + |K_{+}| + |K_{-}| \ge 23 + b_2(M) \; .
\end{split}
\end{equation}
Here the lower bound for $b_3(M)$ corresponds to primitive perpendicular gluing form rigid building blocks (i.e.~$h^{2,1}(Z_\pm) = 0$). Note that $b_2(M)+ b_3(M)$ is always odd when $M$ is constructed via primitive perpendicular matching; this need not be true for more general orthogonal and skew matchings.

We now turn our attention to the more general case of orthogonal gluing, where the pair of $N_\pm$ lattice embeddings need not necessarily be perpendicular inside $\Lambda$. There does not exist any analogous existence result that guarantees a pair of polarizing lattices can be primitively embedded orthogonally inside $\Lambda$. We must instead explicitly check that a given pair of embeddings satisfy \eqref{eq:orthogonal_embeddings}.
Since our database stores only a single primitive embedding for each top building block, our check for possible orthogonal gluings will not be exhaustive. For each pair in $\mathcal{D}'$, where $N=\operatorname{Pic}(Y)$, we check whether the given embeddings of $N_\pm$ are orthogonal, and if so, if they are also perpendicular (i.e. $R=N_+\cap N_-=\{0\}$). 

Out of the $7.2\times10^{9}$ possible pairs we find $1.1\times10^8$ pairs with orthogonal embeddings, $8.0\times10^7$ of which are also perpendicular. This number is much smaller than the $5.1\times10^8$ pairs found to satisfy \eqref{eq:perp_gluing}. That is because this condition is sufficient for the \textit{existence} of primitive perpendicular embeddings whereas our search only checks the whether the configuration of embeddings is perpendicular for the embeddings recorded in $\mathcal{D}'$. Since we only consider one choice of primitive embedding for each polarizing lattice, pairs that fail this check may still admit perpendicular embeddings under a different choice of markings. 
Moreover, \eqref{eq:perp_gluing} is sufficient but not necessary for the existence of a perpendicular embedding configuration, and so the perpendicular embedding configurations we find need not satisfy the sufficient condition. In fact, $7.4\times10^7$ ($\sim92\%$) perpendicular embedding pairs fail to satisfy \eqref{eq:perp_gluing}.

\begin{figure}
    \centering
    \includegraphics[width=0.8\linewidth]{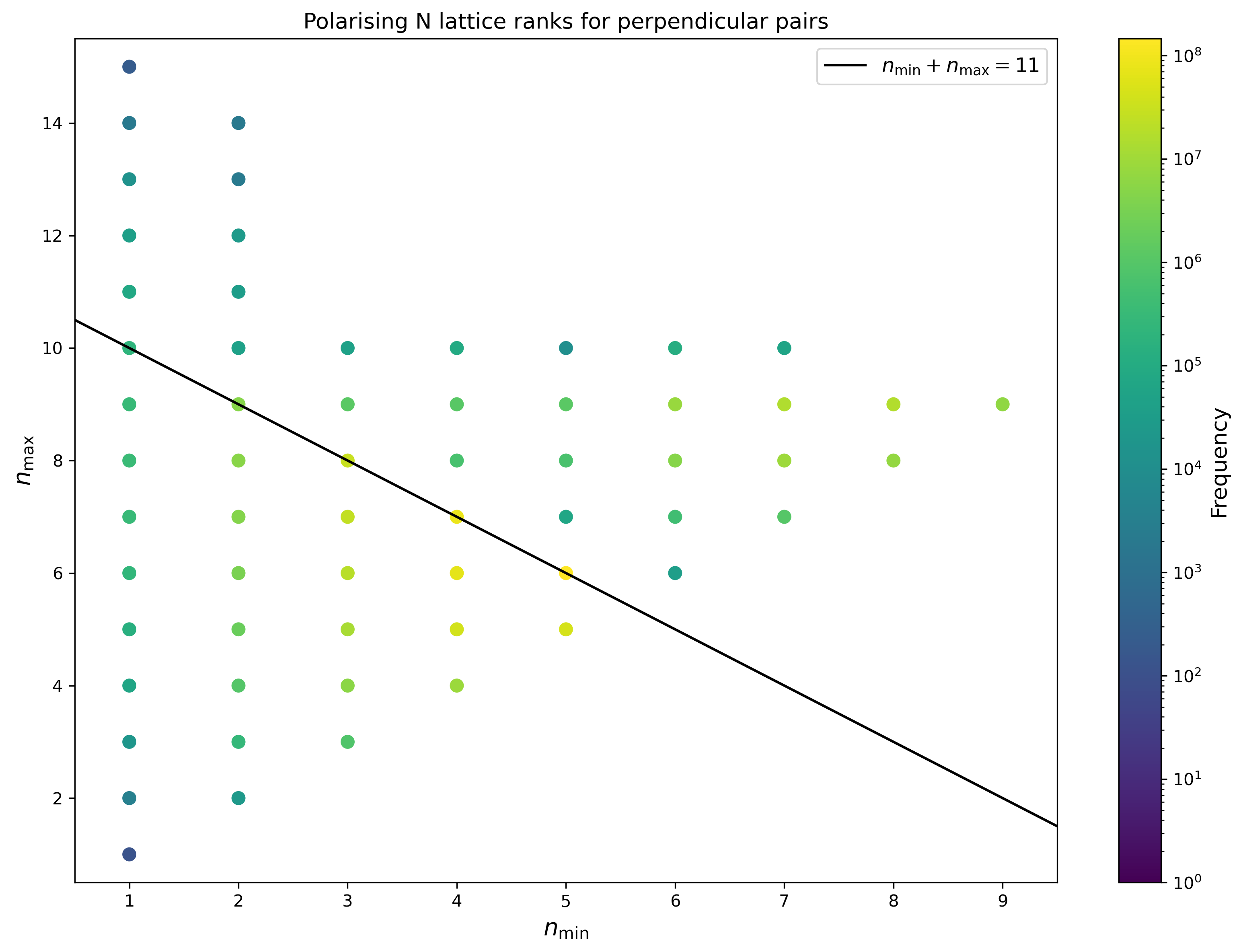}
    \caption{$\max{(N_+,N_-)}$ against $\min{(N_+,N_-)}$ for primitive perpendicular gluing of building blocks built from projecting tops.}
    \label{fig:rankN_perp}
\end{figure}

Figure \ref{fig:rankN_perp} shows the ranks of the two polarizing lattices in our perpendicular matching configurations plotted against one another. The majority of pairs satisfy the sufficient existence condition \eqref{eq:perp_gluing}, with all 30 possible rank combinations satisfying this condition represented. Beyond this we identify a further 31 distinct rank combinations for which perpendicular matchings are realized, although this region is only partially populated.  

\begin{figure}
    \centering
    \includegraphics[width=0.8\linewidth]{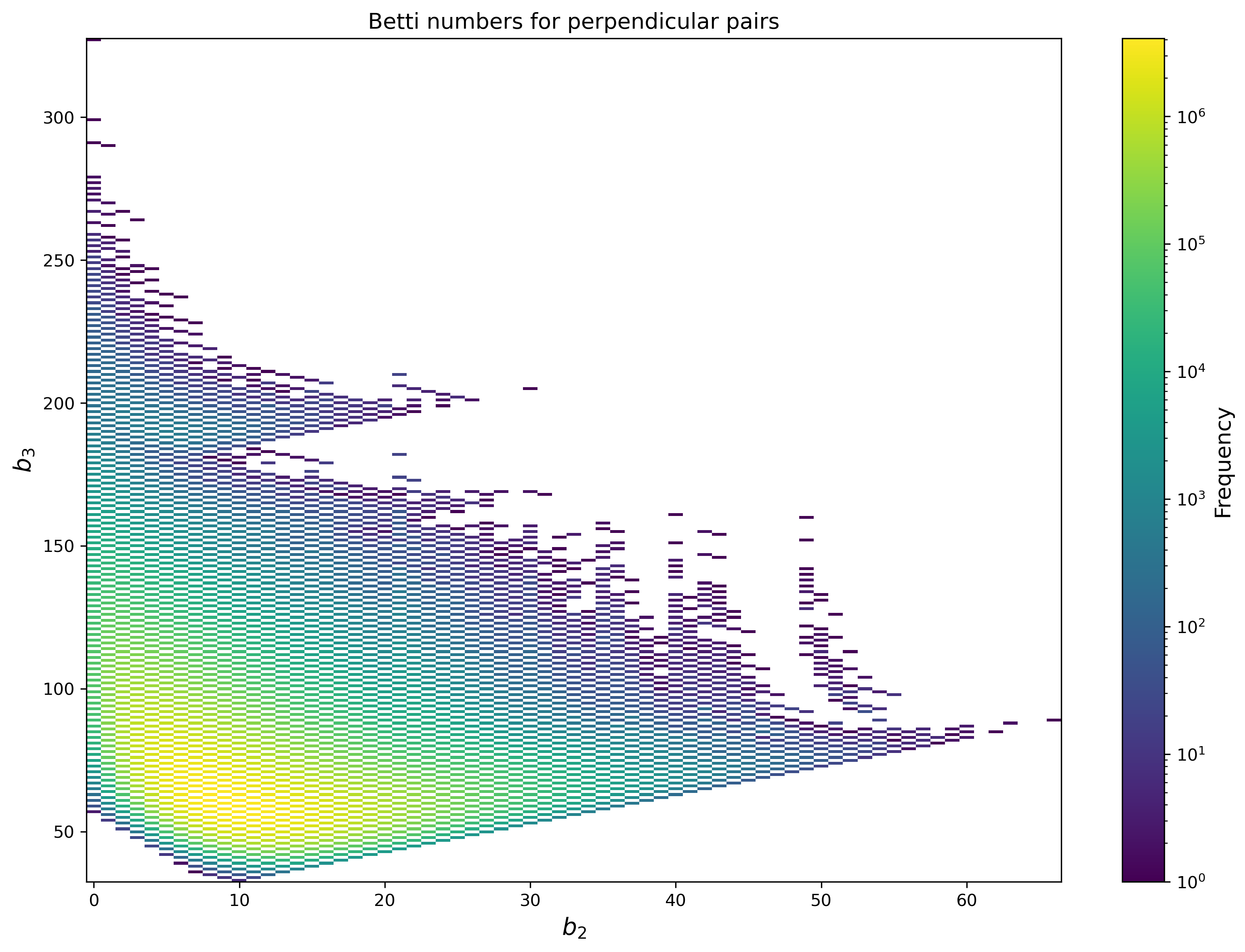}
    \caption{Betti numbers $b_2,b_3$ of twisted connected sum $G_2$ manifolds built from primitive perpendicular gluing of building blocks built from projecting tops.}
    \label{fig:b2_vs_b3_primperpglue}
\end{figure}

We compute the Betti number values of all our perpendicular pairs using \eqref{eq:betti_perp} and show the result in Figure \ref{fig:b2_vs_b3_primperpglue}.
We find that there are 3,155 distinct combinations of $(b_2,b_3)$ with ranges\footnote{The $b_2$ range is almost fully populated, the only missing values are $[61,64,65]$. The missing values for $b_3$ are [252, 260, 261, 265, 268, 269, 272, 274, 276, 278, 280-289, 292-298, 300-326]}
\[
0 \le b_2 \le 66 \; , \; 33 \le b_3 \le 327 \; .
\]
The checkered pattern in the distribution originates from $b_2+b_3$ being odd for perpendicular pairs and the line $b_3 = 23 + b_2$ bounding the distribution from below is the lower bound discussed earlier.

\begin{figure}
    \centering
    \includegraphics[width=0.8\linewidth]{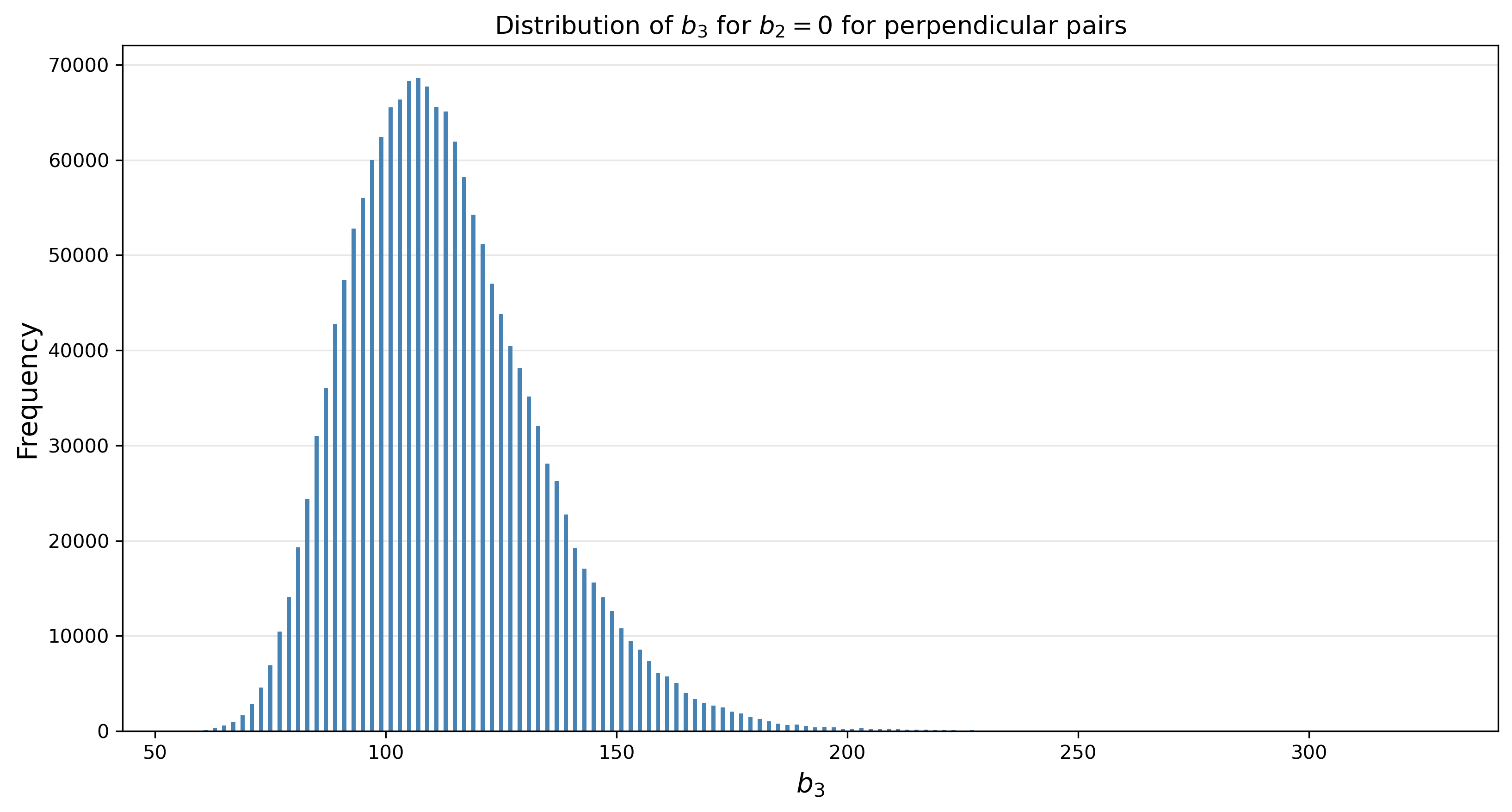}
    \caption{Betti number $b_3$ of 2-connected twisted connected sum $G_2$ manifolds from primitive perpendicular gluing of building blocks built from projecting tops.}
    \label{fig:b3_for_b2_0_primperpglue}
\end{figure}

For comparison, we note that the $G_2$ manifolds created by primitive perpendicular gluing of building blocks of semi-Fano type are all 2-connected and have $b_2=0$ (Lemma 4.29 in \cite{Corti:2012kd}). While we obtain several examples with $b_2=0$, our construction also produces many more distinct pairs of Betti numbers with $b_2\neq0$ and values of $b_3$  both higher and lower than those reported in \cite{Corti:2012kd}. 
Specifically, only about 0.3\% ($1.6\times10^6$) have $b_2=0$. These manifolds exhibit 112 distinct, odd values of $b_3$ in the range $[57,327]$, as shown in Figure \ref{fig:b3_for_b2_0_primperpglue}. For these 2-connected seven-manifolds, Corollary 4.34 of \cite{Corti:2012kd} states that $b_3$ determines the diffeomorphism class of $M$ up to 8 possibilities. We therefore conclude that our database gives, via primitive perpendicular gluing of the associated building blocks, at least $8\times112=896$ diffeomorphism classes of 2-connected $G_2$ manifolds. For comparison, the 2-connected $G_2$-manifolds in \cite{Corti:2012kd} include 70 values of $b_3 \in [55,239]$ are reported, and 560 diffeomorphism classes. 

For the remaining $2.5\times10^7$ orthogonal but not perpendicular pairs we must also check the orthogonal gluing criteria 1 and 3 in \ref{prop:orthogonal_matching}. We find that $3.7\times10^5$ of such pairs have negative definite $R$ and therefore satisfy the first criterion. For the third criterion, relating to existence of appropriate K\"ahler classes on the K3 fibres, a necessary condition\footnote{For building block families of non-symplectic type this criterion is sufficient to guarantee 3. in Proposition \ref{prop:orthogonal_matching}.}, as mentioned in Remark 6.19 of \cite{Corti:2012kd}, is that $R$ contains no $(-2)$-classes. Therefore, for the $3.7\times10^5$ orthogonal non-perpendicular pairs with negative-definite $R$ we determine which contain $(-2)$-classes. After this check we are left with just $489$ pairs. Since the $(-2)$-class condition is only necessary and not sufficient we must still confirm that the ample family cone is non empty inside the intersection lattice. Unfortunately, of the remaining $489$ pairs, no one satisfies both ample cone conditions. This means that we find no pairs that can be glued using orthogonal embeddings that are not also perpendicular. A summary of these breakdowns can be seen in Table \ref{tab:orth-perp-counts}. 

\begin{table}[h]
\centering
\begin{tabular}{lr}
\hline
 & Block pairs \\
\hline
All pairs of building blocks with $N=\mathrm{Pic}(Y)$ & 7{,}164{,}703{,}365 \\
\hline
\multicolumn{2}{l}{\emph{Perpendicular gluing}} \\
$\mathrm{rk}\,N_+ + \mathrm{rk}\,N_- \leq 11$ (perpendicular embeddings exist) & 506{,}089{,}462 \\
Recorded embeddings perpendicular & 80{,}493{,}920 \\
\quad of which $\mathrm{rk}\,N_+ + \mathrm{rk}\,N_- \leq 11$ & 6{,}524{,}398 \\
\quad of which $\mathrm{rk}\,N_+ + \mathrm{rk}\,N_- > 11$ & 73{,}969{,}522 \\
Total perpendicular matching pairs & 580{,}058{,}984 \\
\hline
\multicolumn{2}{l}{\emph{Orthogonal gluing}} \\
Recorded embeddings orthogonal & 105{,}912{,}904 \\
\quad perpendicular, $R=\{0\}$ & 80{,}493{,}920 \\
\quad non-perpendicular, $R\neq\{0\}$ & 25{,}418{,}984 \\
\qquad with $R$ negative definite & 367{,}342 \\
\qquad and no $(-2)$-classes in $R$ & 489 \\
\qquad and K\"ahler cone condition for both building blocks & 0 \\
\hline
\end{tabular}
\caption{Numbers of pairs of building blocks, self-pairs included, among the $119{,}705$ building blocks with $N=\mathrm{Pic}(Y)$. Perpendicular embeddings exist for every pair with $\mathrm{rk}\,N_+ + \mathrm{rk}\,N_- \leq 11$. All other rows refer to the single embedding $N\hookrightarrow\Lambda$ recorded for each building block in $\mathcal{D}'$.}
\label{tab:orth-perp-counts}
\end{table}

\subsection{Skew matching pairs}

To conclude, we look for pairs of building blocks in our dataset that satisfy the necessary conditions for skew matching of Section \ref{sec:skew_matching}. As in the previous subsection, we restrict to the $119{,}705$ building blocks with $N=\mathrm{Pic}(Y)$ and use the single primitive embedding $N\hookrightarrow\Lambda$ recorded for each of them in $\mathcal{D}'$. Since this analysis requires more elaborate analysis, we limit our checks to a uniform random sample of $10{,}000$ unordered pairs of such building blocks. For each pair we check conditions 1-4 of Proposition \ref{prop:necessary_skew_conditions}, and condition 2 of Proposition \ref{prop:skew_matching}. The lattice signature conditions are checked for every pair. For pairs that satisfy all of them, we exhaustively search $\Gamma$ for $(-2)$-classes. If there are none, we check the K\"ahler cone condition using a linear program, using the restricted K\"ahler cones of Appendix \ref{sec:kahler_cones}.

The computation of the restricted K\"ahler cone involves the K\"ahler cone of the smooth toric fourfold which we compute with SageMath. We limit each of these calculations to 60 seconds of wall-clock time. If the calculation does not finish, we treat the condition as unresolved rather than failing. 

Of the $10{,}000$ sampled pairs, $109$ have perpendicular embeddings, $31$ have orthogonal but not perpendicular embeddings, and the remaining $9{,}860$ have skew embeddings. As a consistency check, all $109$ perpendicular pairs pass every condition. Table \ref{tab:skew_pairs} shows how the remaining pairs fare. 
We see that the signature conditions are by far the most restrictive: $88\%$ fail condition 1. Conditions 2 and 3 never eliminate a pair that satisfies condition 1, and for every such pair $\Gamma$ is negative definite of rank $2c-r$. However, $(-2)$-classes in $\Gamma$ eliminate $901$ of the remaining $1{,}191$ pairs. Out of the $290$ pairs without $(-2)$-classes, $100$ also pass the K\"ahler cone condition on both sides and $9$ are left unresolved due to a timeout. These pairs are exactly the pairs with perpendicular embedding configurations.

\begin{table}[h]
    \centering
    \begin{tabular}{lrrr}
    \hline
     & Fail & Unresolved & Remaining \\
    \hline
    Sampled pairs &  &  & $10{,}000$ \\
    Signatures of $W$, $W_\pm$ and $T$ & $8{,}809$ & 0 & $1{,}191$ \\
    $R$ negative definite, $r\le c\le \min(n_+,n_-)-1$ & 0 & 0 & $1{,}191$ \\
    Signatures of $\Gamma_\pm$ & 0 & 0 & $1{,}191$ \\
    $\Gamma$ negative definite of rank $2c-r$, no $(-2)$-classes & $901$ & 0 & $290$ \\
    $\mathrm{Amp}_{\mathcal{Z}_\pm}\cap W_\pm\neq\emptyset$ & $181$ & $9$ & $100$ \\
    \hline
    \end{tabular}
    \caption{The necessary conditions for skew matching of Proposition \ref{prop:necessary_skew_conditions} and Proposition \ref{prop:skew_matching}, applied to the $10{,}000$ randomly sampled pairs of building blocks from projecting tops with $N=\operatorname{Pic}(Y)$. Each pair is counted at the first condition it fails.}
    \label{tab:skew_pairs}
\end{table}

We therefore do not find candidate skew matchings. The necessary matching conditions depend on the relative position of $N_+$ and $N_-$ in $\Lambda$, so other embeddings may well produce candidates. We leave a search over embeddings for future work.
Should skew matchings exist, \eqref{eq:betti} and \eqref{eq:skew_W_ranks} give
\begin{equation}
\begin{split}
b_{2}(M) &= r + |K_{+}| + |K_{-}| \\
b_{3}(M) &= 23 + r - 2c + 2h^{1,2}(Z_{+}) + 2h^{1,2}(Z_{-}) + |K_{+}| + |K_{-}|
\end{split}
\end{equation}
Compared with perpendicular gluing of the same building blocks, $b_2$ increases by $r$ and $b_3$ decreases by $|\Gamma|=2c-r$, so skew matchings could give $G_2$ manifolds below the line $b_3=23-b_2$ bounding the Betti numbers in Figure \ref{fig:b2_vs_b3_primperpglue}.
\section{Conclusions and outlook}
\label{sec:conclusions}

In this paper, we present a classification of four-dimensional projecting tops, thereby providing a framework for the systematic construction of building blocks that may be used to construct compact $G_2$ manifolds via the twisted connected sum (TCS) construction. We consider dual pairs of projecting tops: four-dimensional lattice polytopes $(\lozenge,\lozenge^\circ)$ that project onto a dual pair of three-dimensional reflexive polytopes $(\Delta_F, \Delta_F^\circ)$. The starting point of our classification is the Kreuzer-Skarke list of $4{,}319$ reflexive three-dimensional polytopes which, via Batyrev's constrution, describe families of K3 hypersurfaces in toric varieties. We focus on the $899$ elements from this list that correspond to toric semi-Fano threefolds $Y$ (to understand the motivation behind this, see Section \ref{sec:orthogonal_matching}). For each such element, we construct a complete and non-redundant list of dual pairs of projecting tops, giving us a total of $207{,}765$ unique top pairs. 

Every dual pair of tops defines K3-fibered building blocks $Z_{(\lozenge,\lozenge^\circ)}$ for the TCS construction. From the list of tops, we construct the associated building blocks and, using combinatorial formulae derived from stratification in toric geometry, we compute the Hodge numbers of these building blocks, together with their $N$ and $K$ lattices, which encode the divisor classes of $Z_{(\lozenge,\lozenge^\circ)}$ that restrict to non-trivial, respectively trivial, divisors on a generic K3 fiber. This results in a dataset for building blocks, and correspondingly asymptotically cylindrical Calabi-Yau (ACyl CY) threefolds that result by excising a generic fibre. For each building block, we also explicitly determine one primitive embedding of the polarizing $N$ lattice into the K3 lattice $\Lambda = (-E_8)^{\oplus 2} \oplus U^{\oplus 3}$. These primitive embeddings are not unique, and we leave thorough exploration of $N$-lattice embeddings to future work. 

Having a large dataset of building blocks, we turn to the problem of identifying matching pairs which can be glued to form compact $G_2$ manifolds. We show that whenever the polarizing lattice $N$ equals the Picard lattice of the associated toric semi-Fano threefold $Y$, the building blocks $Z_{(\lozenge,\lozenge^\circ)}$ satisfy a genericity condition that substantially simplifies the matching problem. Within our dataset of projecting tops, $119{,}705$ building blocks satisfy this criterion. Among these, we identify pairs that can be matched using primitive perpendicular gluing, i.e. pairs $Z_+, Z_-$ for which there exist embeddings of $N_+, N_-$ into $\Lambda$ which are orthogonal and have trivial intersection. We identify perpendicular matching pairs in two ways: first, by invoking an existence result based on Nikulin's lattice embedding theorems, which guarantees the existence of a primitive perpendicular configuration of embeddings whenever $|N_+| + |N_-| \le 11$; and second, by using our explicitly constructed primitive embeddings for $N_{\pm}$. In total, this yields around 500 million matching pairs, each giving rise to a compact TCS $G_2$ manifold. We compute the Betti numbers of the resulting manifolds, providing a partial exploration of their topology whilst leaving a more detailed investigation of their topological types to future work. The code used to construct tops and identify matching pairs is available on \href{https://github.com/elliheyes/TCS_tops}{GitHub}, and the data of projecting tops and matching pairs is available on \href{https://huggingface.co/TCSG2tops}{HuggingFace}. 
 
Our construction of TCS $G_2$ manifolds is extensive but far from complete. The construction of building blocks requires a triangulation of the top polytopes, and we have recorded only one such refinement for each example. Other triangulations may result in building blocks, and ACyl CY threefolds, that are topologically distinct from the ones we study; which in turn may result in $G_2$ manifolds that are topologically distinct from the ones in our dataset. In addition, there is room for constructing a much larger set of $G_2$ manifolds by varying the embeddings of the $N$-lattices, and relaxing the perpendicular embeddings constraint. Our building blocks, and $N$ lattice embeddings, have not rendered any orthogonal, but not perpendicular, matching pairs. Varying the embeddings of the polarizing lattices will very likely achieve this, and we hope to come back to this in future work. Turning to skew (i.e., non-orthogonal) matchings, we have provided a framework for their automatized construction by stating necessary lattice theoretic conditions, that can be checked using the explicit embedding $N\hookrightarrow\Lambda$ in our dataset. 
Provided that the relevant genericity condition can be established for the building blocks, this opens up for systematic construction of skew matchings; again, we hope to come back to this in the future.

While this work provides a wealth of examples, there are many open questions within $G_2$ geometry.
For example, it is unknown whether there exist infinitely many distinct topological types of compact seven-manifolds admitting $G_2$ holonomy metrics. Another important problem is determining when two such manifolds are diffeomorphic, and whether the corresponding metrics belong to the same connected component of the moduli space of torsion-free $G_2$ structures. Examples of homeomorphic but non-diffeomorphic manifolds admitting $G_2$-holonomy metrics have been constructed \cite{2014arXiv1411.0656C}, as have examples of disconnected moduli spaces of such metrics \cite{Crowley_2025}, but we do not yet have a full understanding of which smooth structures and moduli components can be realized. 

The diffeomorphism classification problem has been solved by Crowley and Nordstr\"{o}m (CN) for closed, smooth, 2-connected seven-manifolds \cite{Crowley2connected}. Their classification involves topological invariants beyond the Betti numbers, including the cohomology ring, spin characteristic class, torsion linking data and a generalized Eells-Kuiper invariant. 
Among the $G_2$ manifolds arising from our perpendicular matchings, we identify over 1 million examples that are 2-connected. In future work, computing the additional invariants required by CN would allow us to determine the diffeomorphism types of these examples. Such analysis could provide a starting point for investigating whether TCS constructions can yield inequivalent torsion-free $G_2$ structures on the same underlying smooth manifold. 

Another area where our data may be of use is in physics. M-theory compactifications on $G_2$ holonomy manifolds is far behind analogous constructions using string theory and CY manifolds. This dataset of TCS $G_2$ manifolds enables statistical explorations of M theory compactifications. M-theory on smooth $G_2$ manifolds yields Abelian four-dimensional theories, with massive charged particles arising from M2 branes wrapped on two-cycles, and a non-perturbative superpotential resulting from M2 instantons on associative three-cycles. In the TCS construction, one can study conifold degenerations of the $G_2$ manifolds where two- and three-cycles shrink, resulting in non-Abelian gauge groups and massless (and massive) charged matter; this is the reverse of a Higgsing deformation. In the past, this phenomenon has been studied in hand-crafted TCS manifolds \cite{Halverson:2014tya, Halverson:2015vta,Braun:2017uku}. Our data makes systematic explorations of these constructions possible.\footnote{The next challenge is to construct $G_2$ manifolds with the singularity structure needed for chiral matter. While this has been accomplished for non-compact $G_2$ manifolds, it is a hard problem for all constructions of compact $G_2$ manifolds. Some progress using an effective gauge theory description has been made in \cite{Pantev:2009de,Braun:2018vhk}.} 
It also provides a setting where one may look for instances that match recent physics-motivated constructions of $G_2$ manifolds such as \cite{Moritz:2025bsi}.

\section*{Acknowledgements} 
EH would like to thank Corti for useful discussions on orthogonal and hand crafted gluing, Nordstr\"om for stressing the importance of genericity in the matching problem and Muller for valuable discussions of primitive embeddings. We thank the ESI in Vienna, and the programme ``The unreasonable effectiveness of toric geometry" for hospitality during part of this work. EH was previously supported by Schmidt Sciences fellowship and is now supported by a Lindemann Trust fellowship. ML is in part supported by a research grant from Olle Engkvists Stiftelse. Computational resources were, in part, provided by the National Academic Infrastructure for Supercomputing in Sweden (NAISS), funded by the Swedish Research Council, and Imperial College London.

\section*{AI disclosure}
The authors used GPT-6.2, GPT-6 Astra and Claude Opus 5.5 for assisted coding. All code has been subsequently edited and verified by the authors who take full responsibility for the published results.

\appendix

\section{Example of a projecting top}
\label{sec:top_example}

Let us work through an example in detail to bring the discussion of the computation of topological properties of projecting tops from Section \ref{sec:proj-top} to life. Consider the polytope 
\[
\Diamond^\circ = \{ \nu_1, \nu_2,\nu_3,\nu_4, \nu_7, \nu_8 \}_{conv}
\]
defined as the convex hull of the six vertices
\begin{equation}\label{eq:top_example_vertices}
\begin{array}{cccccc}
        \nu_1 & \nu_2 & \nu_3 & \nu_4 & \nu_7 & \nu_8\\
        \begin{pmatrix}
          -1 \\ -2 \\ -2 \\ 0   
        \end{pmatrix} & 
         \begin{pmatrix}
          1 \\ 0 \\ 0 \\ 0   
        \end{pmatrix} & 
         \begin{pmatrix}
          0 \\ 1 \\ 2 \\ 0   
        \end{pmatrix} & 
         \begin{pmatrix}
          0 \\ 1 \\ 0 \\ 0   
        \end{pmatrix}&
      \begin{pmatrix}
          0 \\ 0 \\ 0 \\ 1   
        \end{pmatrix}& 
         \begin{pmatrix}
          0 \\ -1 \\ -1 \\ 1   
        \end{pmatrix}  
    \end{array}\, .
\end{equation}
Besides its vertices and the origin, $\Diamond^\circ$ contains two further integral points which are
\[
    \nu_5 = \begin{pmatrix}
        0 \\
        -1\\
        -1\\
        0
    \end{pmatrix}\, , \quad 
    \nu_6 = \begin{pmatrix}
        0 \\
        1\\
        1\\
        0
    \end{pmatrix}\, . 
\]
$\Diamond^\circ$ obeys $\langle m_e, \Diamond^\circ \rangle \geq 0 $, and \eqref{eq:deftops} determines the dual as
\[
\Diamond = \{ m_1, m_2, \cdots, m_{10}\}_{conv}
\]
with 
\begin{equation}\label{eq:dual_top_example}
    \begin{array}{cccccccccc}
          m_1 & m_2 &m_3 &m_4 &m_5 &m_6 &m_7 &m_8 &m_9 &m_{10} \\
          \begin{pmatrix}
          3 \\ -1 \\ 0 \\ 0   
        \end{pmatrix} & 
              \begin{pmatrix}
          -1 \\ -1 \\ 2 \\ 0   
        \end{pmatrix} & 
           \begin{pmatrix}
          -1 \\ -1 \\ 0 \\ 0   
        \end{pmatrix} & 
            \begin{pmatrix}
          -1 \\ 3 \\ -2 \\ 0   
        \end{pmatrix} & 
          \begin{pmatrix}
          -1 \\ -1 \\ 0 \\ -1   
        \end{pmatrix} &  
        \begin{pmatrix}
          -1 \\ -1 \\ 1 \\ -1   
        \end{pmatrix} & 
        \begin{pmatrix}
          3 \\ -1 \\ 0 \\ -1   
        \end{pmatrix} & 
        \begin{pmatrix}
          1 \\ 1 \\ -1 \\ -1   
        \end{pmatrix} &
        \begin{pmatrix}
          -1 \\ 1 \\ -1 \\ -1   
        \end{pmatrix} & 
        \begin{pmatrix}
          1 \\ -1 \\ 1 \\ -1   
        \end{pmatrix} 
    \end{array}.
\end{equation}
As these are all lattice points and $\langle \Diamond, \nu_e \rangle \leq 0 $ $(\Diamond,\Diamond^\circ)$ form a dual pair of projecting tops. The fibre polytopes are a pair of reflexive polytopes given by $\Delta^\circ_F = \{ \nu_{1,F},\nu_{2,F},\nu_{3,F},\nu_{4,F}\}_{conv}$ and $\Delta_F = \{ m_{1,F},m_{2,F},m_{3,F},m_{4,F}\}_{conv}$ with 

\[
\begin{array}{cccc}
 \nu_{1,F} &\nu_{2,F}&\nu_{3,F}&\nu_{4,F} \\
       \begin{pmatrix}
      -1\\-2\\-2  
    \end{pmatrix} & 
    \begin{pmatrix}
      1\\0\\0
    \end{pmatrix}&
    \begin{pmatrix}
      0\\1\\2
    \end{pmatrix}&
    \begin{pmatrix}
      0\\1\\0  
    \end{pmatrix}
\end{array}\, \ \quad
\begin{array}{cccc}
 m_{1,F} & m_{2,F} & m_{3,F} & m_{4,F} \\
    \begin{pmatrix}
      3\\-1\\0  
    \end{pmatrix} & 
    \begin{pmatrix}
      -1\\-1\\2
    \end{pmatrix}& 
    \begin{pmatrix}
      -1\\-1\\0
    \end{pmatrix}& 
    \begin{pmatrix}
      -1\\3\\-2  
    \end{pmatrix}
    \end{array}.
\]
Note that the two tops indeed have the property that a projection onto the plane $F$ maps $(\Diamond,\Diamond^\circ)$ onto $(\Delta_F,\Delta^\circ_F)$. 

The only lattice points on $\Delta^\circ_F$ besides the vertices and the origin are
\[
    \nu_{5,F} = (0,-1,-1) \, , \quad  \nu_{6,F} = (0,1,0)
\]
and there are no lattice points interior to two-dimensional faces. This implies that the toric ambient space of $S_0$ is semi-Fano \footnote{See Section \ref{sec:orthogonal_matching} for definition and discussion of semi-Fanos.}. 

The weight system of the toric ambient space of $Z_{(\Diamond,\Diamond^\circ)}$ is 
\[
    \begin{array}{ccccccccc|c}
  z_0 & z_1 & z_2 & z_3 & z_4 & z_5 & z_6 & z_7 & z_8 &  \tabularnewline \hline 
      &  1  & 1   & 1   &  1  &     &     &     &   & 4  \\
      &     &     & 1   &  1  &  2  &     &     &   & 4 \\
      &     &     &     &     &  1  &   1 &     &   & 2  \\
   1  &     &     &     &     &     &   1 &     & 1 & 3  \\
   1  &     &     &     &     &     &     &  1  &   & 2 
    \end{array}
\]
where $z_i$ are the homogeneous coordinates associated with rays through $\nu_i$ and we set $\nu_0 = (0,0,0,-1)$. 

The defining polynomial of $Z_{(\lozenge,\lozenge^{\circ})}$ \eqref{eq:tophypersurface} is homogeneous by construction and its multidegree can be read off by looking the monomial associated with $m=(0,0,0,0)$ which is $\prod_{i=1}^8z_i$, so we find the multidegree to be
$(4,4,2,3,2) - (0,0,0,1,1) = (4,4,2,2,1)$. The base $\P^1$ of the K3 fibration has homogeneous coordinates $[z_0:z_7 z_8]$, both of which have multidegree $(0,0,0,1,1)$. Adjunction gives us $c_1(Z) = \sum_{i=0}^8 D_i - \sum_{i=1}^8 D_i = D_0 = [S]$. 

We can now describe the lattice $N_{(\lozenge,\lozenge^\circ)}$. The vertices of $\Delta^\circ_F$ and the interior points of their dual facets are
\[
   \begin{array}{ccc}
   \mbox{vertex}  &  \ell^*(\Theta^{[2]}) \\
    \nu_{1,F}  & 1 \\
     \nu_{2,F} & 1 \\
     \nu_{3,F}  & 1 \\
    \nu_{4,F} & 1 \\
   \end{array} 
\]
which determines that $\rho(D_i) \cdot \rho(D_i) = 0 $ for all four vertices. The edges of $\Delta^\circ_F$ together with their interior points and the number of interior points of the dual edge on $\Delta_F$ are
\[
   \begin{array}{ccc}
   \mbox{vertices of } \Theta^{\circ [1]} & \mbox{interior points of } \Theta^{\circ[1]}& \ell^*(\Theta^{[1]}) \\
    \nu_{1,F} - \nu_{2,F} & (0,-1,-1) & 3 \\
    \nu_{1,F} - \nu_{3,F} & - & 1 \\
    \nu_{1,F} - \nu_{4,F} & - & 1 \\
    \nu_{2,F} - \nu_{3,F} & - & 1 \\
    \nu_{2,F} - \nu_{4,F} & - & 1 \\
    \nu_{3,F} - \nu_{4,F} & (0,1,1) & 3 \\
   \end{array} 
\]
This implies that the non-vanishing intersections between divisors associated with vertices of $\Delta^\circ_F$ are
\[
\begin{aligned}
\rho(D_1) \cdot \rho(D_3) &= 2\\ 
\rho(D_1) \cdot \rho(D_4) &= 2\\ 
 \rho(D_2) \cdot \rho(D_3)&= 2\\ 
  \rho(D_2) \cdot \rho(D_4)&= 2
\end{aligned}
\]
Finally, there are the divisors associated to the interior points of edges of $\Delta^\circ_F$. As the dual edges to the edges containing these have three interior points each, each of these correspond to four disjoint $\P^1$s $D_{5,F}^\alpha$ and $D_{6,F}^\alpha$ for $\alpha = 1 \cdots 4$ on $S_0$. On $S_0$ the non-zero intersections involving these are
\[
\begin{aligned}
    D_{5,F}^\alpha \cdot D_{5,F}^\alpha &= D_{6,F}^\alpha \cdot D_{6,F}^\alpha &= -2 \\ 
        D_{5,F}^\alpha \cdot D_1 &= D_{5,F}^\alpha \cdot D_2 &= 1 \\
         D_{6,F}^\alpha \cdot D_3 &=D_{6,F}^\alpha  \cdot D_4 &= 1 \\
\end{aligned}
\]
The edge  $\nu_{1,F} - \nu_{2,F}$ containing $\nu_{5,F}$ is vertically embedded in $\Diamond^\circ$ and correspondingly there exist divisors $D_{5}^\alpha$ on $Z$ such that $\rho(D_{5}^\alpha) = D_{5,F}^\alpha$ are all individually in the image of $\rho$. However, the edge  $\nu_{3,F} - \nu_{4,F}$ containing $(0,1,0)$ is non-vertically embedded, so that only 
\[
  \rho(D_{6}) =  D_{6,F} = \sum_\alpha D_{6,F}^\alpha 
\]
is in the image of $\rho$.  This divisor is reducible on $S_0$ and has the non-zero intersections 
\[
\begin{aligned}
    D_{6,F}  \cdot D_{6,F}  & = - 8 \\
    D_{6,F}  \cdot \rho(D_3) = D_{6,F}  \cdot \rho(D_4) & = 4
\end{aligned}
\]

Putting it all together, the inner form between divisors in the image of $\rho$ is 
\[
    \begin{pmatrix}
        0 & 2 & 2 & 0 & 1 & 1 & 1 & 1 & 0 \\
        2 & 0 & 0 & 2 & 0 & 0 & 0 & 0 & 4 \\
        2 & 0 & 0 & 2 & 0 & 0 & 0 & 0 & 4 \\
        0 & 2 & 2 & 0 & 1 & 1 & 1 & 1 & 0 \\
        1 & 0 & 0 & 1 & -2 & 0 & 0 & 0 & 0 \\
        1 & 0 & 0 & 1 &  0 & -2& 0 & 0 & 0 \\
        1 & 0 & 0 & 1 &  0 & 0 & -2& 0 & 0 \\
        1 & 0 & 0 & 1 & 0  & 0 & 0 & -2& 0 \\
        0 & 4 & 4 & 0 &  0 & 0 & 0 & 0 & -8
    \end{pmatrix}
\]
where the basis we have chosen is $D_1,D_3,D_4,D_2,D_{5}^1,D_{5}^2,D_{5}^3,D_{5}^4,D_{6}$. 

This is not yet the lattice $N_{(\lozenge,\lozenge^\circ)}$ as we need to mod out by the linear relations inherited from the ambient space. For the divisors on $Z_{(\lozenge,\lozenge^\circ)}$ the linear relations of the ambient toric variety straightforwardly imply
\begin{equation}\label{eq:div-rel}
    \begin{aligned} 
        - D_1  + D_2 &= 0\\
        -2 D_1 + D_3 + D_4  - \sum_\alpha D_5^\alpha + D_6 - D_8  &= 0 \\
        -2 D_1 + 2 D_3 -\sum_\alpha D_5^\alpha + D_6 -D_8 & = 0  
    \end{aligned}
\end{equation}
As $\rho(D_8) = 0$ we find that on $S_0$ we can write 
\[
    \begin{aligned}
        - \rho(D_1)  + \rho(D_2) &= 0\\
        -2 \rho(D_1) + \rho(D_3) + \rho(D_4)  - \sum_\alpha \rho(D_5^\alpha) + \rho(D_6) &= 0 \\
        -2 \rho(D_1) + 2 \rho(D_3) -\sum_\alpha \rho(D_5^\alpha) + \rho(D_6) & = 0  
    \end{aligned}
\]
which allows us to express $\rho(D_1)$, $\rho(D_3)$ and $\rho(D_5^4)$ in terms of the other divisors, so that the inner form on $N_{(\lozenge,\lozenge^\circ)}$ finally becomes
\begin{equation}
I_{N_{(\lozenge,\lozenge^\circ)}} = \begin{pmatrix}
        
        0 & 2 & 0 & 0 & 0 &  4 \\
        2 & 0 & 1 & 1 & 1 &0 \\
        0 & 1 & -2 & 0 & 0 &  0 \\
        0 & 1 &  0 & -2& 0 &  0 \\
        0 & 1 &  0 & 0 & -2&  0 \\
        4 & 0 &  0 & 0 & 0 &  -8
    \end{pmatrix}
\end{equation}
in the basis $D_4,D_2,D_{5}^1,D_{5}^2,D_{5}^3,D_{6}$. Using \eqref{eq:hodgeZ} furthermore determines 
\[
    h^{1,1}(Z_{(\lozenge,\lozenge^\circ)})=8 \, ,  \quad \quad h^{2,1}(Z_{(\lozenge,\lozenge^\circ)}) =13 \, .
\]
We can hence conclude that $|K_{(\lozenge,\lozenge^\circ)}| = 1$. This can also be understood directly from $\Diamond^\circ$. There are only two lattice points above the plane $F$, which correspond to a single reducible K3 fibre with two components that are both in the kernel of $\rho$. The sum of these is homologous to $[S_0]$, so that $\ker(\rho) /[S_0]$ is one-dimensional.

\section{Primitive embeddings of N lattices}
\label{sec:primitive_embeddings}

In this section, we review the notion of primitive embeddings and describe how they are implemented computationally. For a summary of lattice theory, including some of Nikulin's results see \cite{MR3586372}.

Let $S$ and $L$ be integral lattices. An embedding $S\hookrightarrow L$ is called primitive if the quotient $L/S$ is torsion-free. 
In \cite{Nikulin_1980} Nikulin provides necessary and sufficient conditions for the existence of primitive embeddings in terms of lattice invariants. Furthermore, the author also provides methods to compute primitive embeddings of any even lattice into another even lattice of a given genus (see Proposition 1.15.1).

\begin{theorem}[Theorem 1.12.2 in \cite{Nikulin_1980}]
\label{thm:prim_embed}
    Let $S$ and $L$ be even lattices. Then a primitive embedding $S\hookrightarrow L$ exists if and only if there exists a lattice $T$ such that 
    \begin{enumerate}
        \item $T$ has the signature
        \[
        \text{sign}(T)=\text{sign}(L)-\text{sign}(S),
        \]
        \item the discriminant forms satisfy $q_{T}\cong-q_{S}$.
    \end{enumerate}
\end{theorem}

In our application, the ambient lattice is the K3 lattice $\Lambda$ which is even and unimodular. This leads to major simplifications. 

\begin{theorem}[Theorem 1.12.4 in \cite{Nikulin_1980}]
\label{thm:unimod_prim_embed}
    Let $S$ be an even lattice of signature $(s_{+},s_{-})$ and $L$ an even, unimodular lattice of signature $(l_{+},l_{-})$. Then a primitive embedding $S\hookrightarrow L$ exists if the following conditions hold:
    \begin{enumerate}
        \item $l_{+}-l_{-}\equiv0\mod8$
        \item $l_{+}-s_{+}\geq0$
        \item $l_{-}-s_{-}\geq0$
        \item $l_{+}+l_{-}-s_{+}-s_{-}>l(A_{S})$
    \end{enumerate}
    where $l(A_{q_{S}})$ is the minimal number of generators of the discriminant group $A_{S}=S^{*}/S$.
\end{theorem}

The K3 lattice has signature $(3,19)$ and so the first condition is automatically satisfied. The $N$ lattices have signature $(1,|N|-1)$ and so $l_{+}-s_{+}=3-1=2\geq0$ and the second condition also holds. The third condition in our case is $|N|\leq20$. Since the bound on the Picard rank of a complex K3 surface $S$ is 20, and $N$ is the polarising lattice inside $\text{Pic}(S)$, it cannot have rank greater than 20 and the third condition is therefore always satisfied. That leaves only the final condition, which translates to $22-|N|>l(A_{N})$. By the definition of a building block (\ref{def:building_block}) $N$ must embed primitively into $L$. This means that $l(A_{N})+|N|<22$. 

In practice, to compute the primitive embeddings $N\hookrightarrow\Lambda$ from our list of building blocks we use the Oscar routine
\[
\texttt{primitive\textunderscore embeddings}(L::\texttt{ZZlat},S::\texttt{ZZlat};\texttt{classification}::\texttt{Symbol}=:\texttt{sub})
\]
provided by Müller and Brandhorst \cite{oscar_primitive_embeddings}\footnote{As well as proving existence of primitive embeddings, Nikulin also provides a method for constructing primitive embeddings into even lattices (see Proposition 1.15.1 \cite{Nikulin_1980}). The Oscar \texttt{primitive\textunderscore embeddings} function is based on these results and generalises for embeddings into odd lattices.}.

Setting $\texttt{classification}==:\texttt{emb}$, if a primitive embedding $S\hookrightarrow L$ exists, then the function outputs a list of representatives for all isomorphism classes of primitive embeddings of $S$ in $L$ up to the action of $O(q)$ where $q$ is the discriminant group of $L$. The elements of this list are triples $(L',S',T')$, where $L'$ is isometric to $L$, $S'$ is a primitive sublattice of $L'$ isometric to $S$ and $T'$ is the orthogonal complement of $S'$ in $L'$.

In our application, we take $S=N$ and $L=\Lambda$. The matching check involves intersections between the $N_{\pm}$ and $T_{\pm}$ lattices, which means that we need the embeddings to be defined inside the same fixed copy of $\Lambda$. 
Therefore, after computing the primitive embedding of $N$, we construct a lattice isometry 
\begin{equation}
    \phi:\Lambda'\rightarrow \Lambda,
\end{equation}
and with this map $N'$ and $T'$ into the standard form $\Lambda=(-E_{8})^{\oplus2}\oplus U^{\oplus3}$. 

To construct $\phi$ we first apply LLL basis reduction on the Gram matrix of $\Lambda'$. We then split off the three copies of $U$. The remaining block $M_{16}$ is a rank 16 even, negative definite and unimodular lattice. 
There are just two possible isometry classes:
\[
M_{16}\cong E_8(-1)^{\oplus 2}
\qquad\text{or}\qquad
M_{16}\cong D_{16}^{+}(-1).
\]

In the first case, the Oscar function
\texttt{is\_isometric\_with\_isometry} is used to construct an explicit
isometry
\begin{equation}
    \psi_{16}\colon M_{16}\longrightarrow E_8(-1)^{\oplus 2}.
\end{equation}
Combining this with the identity on $U^{\oplus 3}$ gives the required
isometry $\phi$ from $\Lambda'$ to the standard decomposition of $\Lambda$.

For the second case, we first construct an alternative
adapted basis of the fixed lattice $\Lambda$ exhibiting the decomposition
\[
\Lambda\cong D_{16}^{+}(-1)\oplus U^{\oplus 3}.
\]
This realises explicitly the stable isometry
\[
D_{16}^{+}(-1)\oplus U \cong E_8(-1)^{\oplus 2}\oplus U.
\]
More precisely, a new hyperbolic plane is found inside the standard summand
$E_8(-1)^{\oplus 2}\oplus U$ whose orthogonal complement is isometric to
\(D_{16}^{+}(-1)\); the other two copies of $U$ are left unchanged.  We
then use \texttt{is\_isometric\_with\_isometry} to construct
\begin{equation}
    \psi_{16}\colon M_{16}\longrightarrow D_{16}^{+}(-1)
\end{equation}
and again combine it with the identity on $U^{\oplus 3}$ to obtain $\phi$.

In both cases, Oscar's isometry routine is applied only to the
negative-definite rank 16 summands, where it constructs the required
explicit isometry using the Plesken--Souvignier method.
In this way, every primitive embedding $N\hookrightarrow\Lambda$ is transformed into the same fixed copy of the K3 lattice, allowing intersections like $N_{+}\cap T_{-}$ to be computed directly.

\section{Restricted K\"ahler cones}
\label{sec:kahler_cones}

The third condition in Proposition \ref{prop:orthogonal_matching} requires that the K\"ahler cones of the building block threefolds, restricted to their respective K3 surfaces, $\mathcal{K}(Z_\pm)|_{S_\pm}$, have non-empty interior in the subspaces $(N_\pm\otimes\mathbb{R})\cap (T_\mp\otimes\mathbb{R})$. In this section, we describe how we compute these restricted K\"ahler cones for the building blocks in our dataset and verify the required intersection condition.

\begin{definition}
    Let $X$ be a compact complex manifold. A K\"ahler form $\omega$ is a real, closed $(1,1)$-form satisfying $\omega(v,Jv)>0$ for all nonzero tangent vectors $v$. The K\"ahler cone is the set of all K\"ahler classes:
    \[
    \mathcal{K}(X)=\left\{[\omega]\in H^{1,1}(X,\mathbb{R})| \omega \text{ is a Kähler form}\right\}.
    \]
\end{definition}

Alternatively, the K\"ahler cone is defined as the interior of the nef cone:
\[
\text{Nef}(X) = \left\{[D]\in \text{Pic}(X)_{\mathbb{R}}|D\cdot C\geq0 \text{ for all curves }C\right\}.
\]
Let $\{[D_{1}],...,[D_{n}]\}$ be a basis of divisor classes of $\text{Pic}(X)$. Then a general divisor of $X$ can be written as $\mathbf{D}=\sum_{i=1}^{n}t_{i}D_{i}$, and the K\"ahler cone as
\[
\mathcal{K}(X) = \left\{(t_{1},...,t_{n}) \Big| \sum_{i=1}^{n}t_{i}(D_{i}\cdot C)>0 \text{ for all curves $C$}\right\}.
\]
This is a polyhedral cone described in terms of toric divisors (coefficients $t_{i}$).

In our case, we wish to compute the K\"ahler cone of the threefold $Z$ restricted to the K3 surface $S$.\footnote{Note that there is a distinction between $\mathcal{K}(Z)|_{S}$, which includes the K\"ahler classes on $S$ that extend to Kähler classes on $Z$, and the full K\"ahler cone $\mathcal{K}(S)$ of the K3 surfaces. $\mathcal{K}(S)$ is defined by positivity on all effective curves in $S$ including those that may not be ambient (e.g. (-2)-curves appearing only inside the K3).} 
We first define the ambient toric fourfold $\mathbb{P}_{\Sigma_{n}}$ from the normal fan $\Sigma_{n}(\Diamond)$. This is generally singular and so we further resolve this to obtain the smooth toric fourfold $\mathbb{P}_{\Sigma}$ from the refined fan $\Sigma$ where all lattice points of $\Diamond^{\circ}$ act as ray generators.
We compute the K\"ahler cone of this 
\[
    \mathcal{K}(\mathbb{P}_{\Sigma})=\mathrm{Cone}(\mathbf{k}_{1},\ldots,\mathbf{k}_{l}),
\]
where
\[
\mathbf{k}_{i}=\sum_{j=1}^{n}t^{i}_{j}D_{j}
\] 
are the extremal rays expressed in the basis $\{[D_{1}],...,[D_{n}]\}$ of $\text{Pic}(\mathbb{P}_{\Sigma})$.
Since the building block $Z$ is realised as a hypersurface in $\mathbb{P}_{\Sigma}$(\ref{eq:tophypersurface}), its K\"ahler cone is obtained by restricting the K\"ahler cone of the ambient toric fourfold to divisors on the hypersurfaces.

Next, for each toric divisor corresponding to a ray in the normal fan $\Sigma_{n}(\Diamond)$, we determine its restriction to the generic K3 fibre and express this restriction in the chosen basis of $N$. This produces a linear map $R$ whose image consists precisely of the divisor classes on the K3 surface inherited from the ambient toric variety. 

More explicitly, let $\mathbf{D}_{r}$ denote the prime toric divisor in $\mathbb{P}_{\Sigma}$ corresponding to a ray $r$ in $\Sigma_{n}(\Diamond)$, and let $p_{r}$ denote the associated lattice point in $\Diamond^{\circ}$.
If $p_{r}\notin\Delta_{F}^\circ$, then the corresponding toric divisor does not meet the generic fibre and hence restricts trivailly
\[
\mathbf{D}_{r}|_{S} = 0.
\]
On the other hand, if the lattice point does lie in $\Delta_{F^{\circ}}$, then $\mathbf{D}_{r}$ restricts to a divisor on the K3 surface and the restriction can be written in terms of the $N$ basis
\[
\mathbf{D}_{r}|_S = \sum_{j=1}^{m}
a_{j} \tilde{D}_{j} ,
\]
where $\{[\tilde{D}_1],\ldots,[\tilde{D}_{m}]\}$ is the basis set of divisor classes of $N$.
With this we can define the $n \times m$ restriction matrix $R$ whose rows are the coordinates of the $\text{Pic}(\mathbb{P}_{\Sigma})$ basis restricted to the K3 surface expressed in the chosen basis of $N$. 
If $\mathbf{D}=\sum_{i=1}^{n}t_{i}D_{i}$ is a divisor on the ambient toric fourfold $\mathbb{P}_{\Sigma}$ expressed in the toric divisor basis, then its restriction to the K3 fibre is obtained by matrix multiplication:
\begin{equation}
\mathbf{D}|_S = R \cdot (t_1,\ldots,t_n)^{T} .
\end{equation}
Thus the matrix $R$ provides an explicit description of how ambient divisor classes descend to divisor classes on the K3 fibre. Applying $R$ to each extremal ray $\mathbf{k}_{i}$ of the ambient K\"ahler cone yields the generators of the restricted cone
\begin{equation}
\mathcal K(Z)|_{S} = \mathrm{Cone}(R(\mathbf{k}_{1}),\ldots,R(\mathbf{k}_{l})) \subset N_{\mathbb{R}}.
\end{equation}

Let $B_{N_{\pm}\cap T_{\mp}}$ be a basis matrix whose rows form a basis of $N_{\pm}\cap T_{\mp}$ expressed in the chosen basis of $N_{\pm}$.
The row space of $B_{N_{\pm}\cap T_{\mp}}$ determines a linear subspace of $N_{\pm}\otimes\mathbb{R}$. We intersect this subspace with the polyhedral cone $\mathcal{K}(Z_{\pm})|_{S_{\pm}}$. The matching condition is satisfied precisely when the resulting polyhedral cone
\[
\mathcal{K}(Z_{\pm})|_{S_{\pm}} \cap ((N_\pm\otimes\mathbb{R})\cap (T_\mp\otimes\mathbb{R}))
\]
has non-empty interior.
If this is true, then there exists a Kähler class on $Z_{\pm}$ whose restriction to the K3 fibre $S_{\pm}$ lies in the lattice $N_{\pm}\cap T_{\mp}$.

\bibliographystyle{JHEP.bst}
\bibliography{bibfile}
\end{document}